\documentclass[twocolumn]{aastex631}

\usepackage{amsmath}
\usepackage{array}
\usepackage{tabularx}
\usepackage{hyperref}

\newcommand{\tatiana}[1]{{\color{black} #1}}

\newcommand{\tatianagmh}[1]{{\color{black} #1}}

\newcommand{\V}[1]{{\texttt{v0.#1}}}
\newcommand{\rel}{{\texttt{reliability}}}
\newcommand{\sci}{{\textit{Science}}}
\newcommand{\tmpl}{{\textit{Template}}}
\newcommand{\diff}{{\textit{Difference}}}
\newcommand{\R}{{\texttt{Real}}}
\newcommand{\B}{{\texttt{Bogus}}}
\newcommand{\DiaSource}{{\texttt{DiaSource}}}

\def\eg{{\it e.g.,}}
\def\ie{{\it i.e.,}}

\begin{document}

\title{The Real-Bogus Machine Learning Model for the Vera C. Rubin Observatory}

\author[0000-0002-5947-2454]{Tatiana Acero-Cuellar}
\affiliation{Department of Physics and Astronomy,
University of Delaware, 
Newark, DE 19716, USA}

\author[0000-0001-8018-5348]{Eric C. Bellm}
\affiliation{DIRAC Institute, Department of Astronomy, University of Washington, 3910
15th Avenue NE, Seattle, WA 98195, USA}

\author[0000-0003-1953-8727]{Federica B. Bianco}
\affiliation{Department of Physics and Astronomy,
University of Delaware, 
Newark, DE 19716, USA}
\affiliation{Joseph R. Biden, Jr. School of Public Policy and Administration, 
University of Delaware, 
Newark, DE 19716, USA}
\affiliation{Data Science Institute, 
University of Delaware, 
Newark, DE 19716, USA}
\affiliation{Vera C. Rubin Observatory, Tucson, AZ 85719, USA}
\author[0000-0002-8687-0669]{Bruno O. Sánchez}
\affiliation{Aix Marseille Univ, CNRS/IN2P3, CPPM, Marseille, France}
\author[0000-0003-2764-7093]{Masao Sako}
\affiliation{Department of Physics and Astronomy, University of Pennsylvania, Philadelphia, PA 19104, USA}
\author[0009-0003-5741-2436]{Adi Inada}
\affiliation{Department of Physics and Astronomy, University of Pennsylvania, Philadelphia, PA 19104, USA}
\author[0009-0009-2880-2623]{Harshit Rai}
\affiliation{Databricks, Inc., 160 Spear St 15th floor, San Francisco, CA 94105, USA (Work performed while the author was at University of Washington)}




\begin{abstract}
We present the machine learning reliability (Real/Bogus) model for the Vera C. Rubin Observatory. The model is a Convolutional Neural Network (CNN) that is applied to all image difference detections in the Rubin data. The model is trained as a binary Real/Bogus classifier, but in practice, it predicts a reliability score between 0 and 1 that indicates a higher probability that the detection is a true astrophysical event (Real=1) or an artifact (Bogus=0). The model's architecture is designed to meet the performance requirements for the reliability metric, as described in the observatory requirements documents. Additionally, since the computing of the reliability score is part of the Alert Production Pipeline, a light CNN was chosen such that the model's inference time does not prohibit the system from reaching the 60-second limit for alert delivery (24ms per detection). 
The model was trained initially using synthetic sources. Here, we also describe the Zooniverse Citizen Science Project,  ``Rubin Difference Detectives,'' that allows the inclusion of real astrophysical sources in the training data. We performed an exhaustive analysis to test and understand the performance of the model against random subsets of the Rubin detection cross-matched with genuine astrophysical sources and an information-theory-driven analysis of how the CNN's internal representation relates to source catalog features. 
\end{abstract}



\section{Introduction} 
\label{sec:intro}
Transient detection —identifying objects that change brightness in the night sky— is at the core of many optical astrophysical surveys. Algorithms compare a new image against a reference template, producing a difference image; any significant residual is considered a candidate transient \citep{alard1998method, zackay2016proper}. This process is typically referred to as Difference Image Analysis (DIA). The task of identifying true astrophysical changes among the detections has historically relied on visual inspections; today, automated machine learning (ML) algorithms (\eg{} \citealt{goldstein2015automated, lin2018machine, duev2019real, weston2024training}) handle the task. These algorithms assign to each candidate a score from 0 (bogus artifact) to 1 (confident real transient). This automated process is called Real/Bogus classification \citep{bloom2012automating}.

Difference imaging requires matching exposures taken at distinct times and under different atmospheric conditions; it is prone to artifacts. These artifacts dominate transient surveys: \cite{goldstein2015automated} reported that 93\% of all detections from the Dark Energy Survey supernova program \citep[DES-SN]{bernstein2012supernova} were artifacts; early Rubin Observatory commissioning data, Data Preview 1 \citep[DP1]{RTN-095}, show a comparable 1:9 real-to-bogus ratio. The Real/Bogus classifiers only use the features of the current detection; they ignore any prior information about the source, even if available. In other words, classification is performed per single-point detection, not per object or across its light-curve history. Thus, any degradation in image quality, from poor seeing, mismatched point-spread functions, or imperfect subtraction, propagates directly into classification performance.


Large optical telescopes collect millions of events per night. The Zwicky Transient Facility \citep[ZTF]{bellm2019zwicky} delivers $\sim$1 million nightly detections \citep{patterson2019zwicky}, while the Vera C. Rubin Observatory is expected to produce $\sim$7 million per night once at full capacity \citep{2019ApJ...873..111I}.

Given this data volume and the need for cross-survey interoperability to enable rapid follow-up, detections are delivered to the public as real-time alert streams \citep{patterson2019zwicky}. Alert Brokers curate and transform these streams into digestible information. Each broker applies distinct pipelines motivated by specific science goals, ranging from feature-based filters and machine-learning object classifiers to candidate identification for follow-up and cloud-based data access (\eg{} \citealt{smith2019lasair, nordin2019transient, matheson2021antares, carrasco2021alert, 2021MNRAS.501.3272M, wood2024pitt, jegou2026boom}).

Beyond survey-level and broker-level classification pipelines, the community has developed specialized ML approaches for Real/Bogus and difference-image analysis. These include deep-learning classifiers \citep{cabrera2017deep, sedaghat2018effective, killestein2021transient, acero2023s, inada2026transformer}.


The National Science Foundation (NSF) - Department of Energy (DOE) Vera C. Rubin Observatory is a new optical ground-based facility on Cerro Pachón in Chile. The observatory is equipped with the LSST Camera \citep[LSSTCam]{10.71929/rubin/2571927}, a 3.2-gigapixel camera with a 0.2 arcsec/pixel resolution, enabling deep, high-cadence imaging across the southern sky. The Legacy Survey of Space and Time \citep[LSST]{2019ApJ...873..111I} is designed to collect data over 10 years, covering the full southern sky every few nights using six different optical filters, ranging from 320 nm with the \textit{u} band to 1050 nm with the \textit{y} band. The LSST is designed to advance knowledge in four key areas: probing dark energy and dark matter, taking an inventory of the solar system, exploring the transient optical sky, and mapping the Milky Way \citep{2019ApJ...873..111I}. 

Here we focus on LSST as a Time Domain Astronomy Survey. Time-domain science relies on high-quality images and precise image-processing algorithms to create a reliable difference image; any residual in this image is a potential time-changing object. Time-domain science benefits from rapid data processing and rapid public alert distribution, which facilitate spectroscopic or multi-wavelength follow-ups, maximizing the scientific return from fast-changing, rare, and short-lived transients (\eg{} kilonovae, 
\citealt[][and references therein]{hambleton2023rubin}). 

The LSST Data Management (DM) system processes the raw data, and it is divided into two main components: Prompt Processing \citep{10.71929/rubin/3019817} and Data Release Processing \citep{RTN-095, RTN-111}. The latter is designed to annually reprocess all data collected to date with the most recent version of the pipeline \citep{10.71929/rubin/2570545}. The former is designed to enable real-time science, including discovery of solar-system objects, by automatically and efficiently comparing deep template images with newer exposures and detecting point sources that have changed position or luminosity. All statistically relevant changes generate an alert and are distributed to alert Brokers within 60-120 seconds of observation  \citep{2019ApJ...873..111I, RTN-011, DMTN-102}, who then share them publicly.
The Observatory System Specifications \citep[OSS]{LSE-30} explicitly require a reliability metric for all difference-imaging detections. The metric has to meet performance requirements by evaluating against simulated and ground-truth data (known objects: asteroids, variable stars, supernovae). 
The design and evaluation of this metric is a component of the Prompt Processing pipeline, and is referred to as the ``Rubin ML-reliability model''.


Machine Learning (ML) tools have been implemented in several optical astronomical facilities to differentiate a \R\ detection from a \B\ one by assigning a reliability score between 0 and 1. The main use of the score has been to remove artifacts caused by non-astrophysical sources.

The Dark Energy Survey \citep[DES]{dark2005dark} incorporates a Random Forest-based model called \textsc{autoscan} \citep{goldstein2015automated} into its Image Processing Pipeline \citep{morganson2018dark}. This model takes as input various quantities measured from the \sci, \tmpl\ and \diff\ images centered on the detected source. Beyond being part of the Image Processing Pipeline, \textsc{autoscan} was used as a filtering tool to help identify the optical counterpart of the Binary Neutron Star Merger LIGO/Virgo GW170817 \citep{soares2017electromagnetic}; only detections with a score $\ge 0.70$ were accepted as candidates.

As a precursor to LSST, the Zwicky Transient Facility \citep[ZTF]{bellm2019zwicky} is an important precedent to our work. The ZTF alert stream \cite{patterson2019zwicky} reports two \R -\B\ scores\footnote{\url{https://zwickytransientfacility.github.io/ztf-avro-alert/schema.html}}: \texttt{rb} and \texttt{drb}. The \texttt{rb} score is generated by a Random Forest-based model \citep{mahabal2019machine}, which takes as input various features extracted or measured from the \sci, \tmpl\ and \diff\ images centered on the detected source. The \texttt{drb} score is generated by a Deep Learning (DL)-based model \citep[\textsc{braai}]{duev2019real}, which takes as input the \sci, \tmpl\ and \diff\ postage stamps of size $64\times64$ centered on the detected source. Later, in \cite{rehemtulla2024zwicky}, the ZTF Bright Transient Survey \citep[BTS]{fremling2020zwicky} introduced the \texttt{BTSBot}, a multimodal CNN that assigns a bright transient score to ZTF detections using pixel and feature data. The score is used to identify possible targets for spectroscopic follow-up. \textsc{braai} is incorporated into the family of ML models that compose \texttt{BTSBot}.

In addition to using reliability scores within a survey to limit the distribution of spurious detections, reliability scores have also been used in downstream science applications, for example by applying science-specific thresholds. 
Two ZTF examples are the search for Gamma-Ray Bursts (GRB) optical counterparts by applying a \texttt{rb} threshold score of \texttt{rb} $>$ 0.15 \citep{coughlin20192900, ahumada2021discovery}, and the search for neutron star–black hole
mergers by applying a threshold of \texttt{rb} $>$ 0.25 in \cite{anand2021optical}, while the ZTF BTS has used
the \texttt{drb} to remove artifacts and minimize the number of false positives \citep{fremling2020zwicky}. 
The ZTF Source Classification Project \citep{van2021ztf} is a framework implemented across all ZTF data to classify variable objects using their light curves \citep{van2021ztf, healy2024ztf}. This project uses the mean of the \texttt{drb} score of the source alerts (detections in the light curve).
Since two ZTF \texttt{Real-Bogus} scores derived independently are available, some projects used them in combination.
In \cite{perley2020zwicky}, a set of filters is applied to reduce false positives; among these steps, two rely on the \R -\B\ scores: a \texttt{rb} threshold (which changes depending on the magnitude of the source, with an acceptance threshold of at least $\ge 0.20$), and a constant threshold for \texttt{drb} of $0.10$. 

Examples of time-domain applications that use an automatically generated \R -\B\ score could go on indefinitely. This summary highlights the importance of implementing a tool that assigns a \R -\B\ score capable of reliably differentiating artifacts from real astrophysical detections, and of how a single number cannot and should not be expected to be a reliable metric for all transients.

This paper presents the ML-reliability model for the NSF–DOE Vera C. Rubin Observatory, a lightweight Convolutional Neural Network that assigns a reliability score (hereafter \rel ) between 0 and 1 to all DIA detections made by Rubin. 
The labels are gathered with a combination of fake injection and labeled detections obtained \tatiana{by, first, cross-matching LSST detections with transient surveys, and by, second} analyzing classifications given by the core development team, Rubin Observatory members, and citizen scientists through the Zooniverse\footnote{\url{https://www.zooniverse.org/}} 
 project called `Rubin Difference Detectives'.\footnote{\url{https://www.zooniverse.org/projects/ebellm/rubin-difference-detectives}.}  \tatiana{Zooniverse is an online platform designed to connect scientific research with non-expert volunteers across the globe.}
Here we report on the design of the ML-reliability model, on its estimated performance on commissioning and early LSST data, on the collection of labels that enabled its training, and on an information-theory-based inspection of the CNN latent space that aids in its interpretability. The trained weights and model architecture are available at \url{https://huggingface.co/taceroc/ML_RealBogus_Rubin}.

\section{Alert Production of the Rubin Observatory}
The Rubin Observatory is designed to detect changes in the sky across timescales ranging from one minute to ten years (the duration of the survey, \citealt{LPM-17}). 
Each detected change, such as a change in brightness or a moving object, is reported in the form of an Alert \citep{LSE-61}. The Alert Production \citep[AP]{10.71929/rubin/3019817} is the component of the Prompt Processing Pipeline that creates and sends out the alert packages.

\subsection{The LSST Difference Image Analysis pipeline} \label{sec:diffimg}


Transient source detection is performed on a \diff\ image obtained by subtracting from new sky images (\sci) a high-quality coadd image (\tmpl) \citep{DMTN-107} that represents the static sky.
The subtraction technique, usually referred to as Difference Image Analysis (DIA) is responsible for equalizing all instrumental and atmospheric effects between the \tmpl{} and \sci. This is achieved by means of convolution transformations of the \tmpl,  which typically should have better image properties than the \sci{} image.

The DIA approach used by Rubin to process data is implemented in the LSST Science Pipelines and is described in \citet{10.71929/rubin/2570545}.
The current pipeline\footnote{\url{https://pipelines.lsst.io/modules/lsst.ip.diffim/AL_implementation.html}} implements a decorrelated version of the Alard-Lupton algorithm \citep[AL]{alard1998method}. The AL method solves for a $\text{Kernel}$ such that:
\begin{equation*}
    \text{Min}\left[\text{\tmpl} \otimes \text{Kernel} - \text{\sci}\right].
\end{equation*}
A second image-space convolution by a decorrelation kernel accounts for the finite noise in the template image \citep{DMTN-021}.
 


\subsection{Source detection} 

Sources in the difference image are detected by convolving the difference image with its PSF and finding peaks within this match-filtered image \citep[see][]{10.71929/rubin/2570545}.
A minimum detection threshold of SNR $\ge 5$ is used to identify a source, referred to as a \DiaSource{} \citep{LPM-17}. 

However, as discussed in \autoref{sec:intro}, these detections are dominated by artifacts (\eg{} poor PSF matches, poor source alignment, instrument artifacts in the \sci\ image, etc.).

Some artifacts are removed at this stage by applying different filters based on flags and other morphological features, \citep[\eg{}][]{RTN-095}. For the accepted \DiaSource s, forced photometry is performed, and the \rel\ (\R -\B\ score) is computed by applying the ML-reliability model. 
Finally, the pipelines associate the newly detected \DiaSource s into DIAObjects and Solar System Objects (SSObjects) \citep{LDM-151}.

Alert packets (including the \rel ) are created from each \DiaSource{} detection and then distributed to the world (via Brokers, see \autoref{sec:intro}). Alerts are key and timely for the follow-up of rapidly changing or otherwise interesting objects.
It is a Rubin requirement that 98\% of all alerts for each visit must be delivered within the allocated time after the end of data collection (target 60 seconds, minimum requirement two minutes). This means that the entire AP pipeline per visit, including DIA and the computation of the reliability score, must be completed in a few minutes \citep{LPM-17, LSE-61}.

\subsection{Rubin Requirements for the reliability score}\label{sec:req-ML-reliability model}
Rubin requirements from \cite
{LSE-30} define \textit{Difference Source Spurious Probability Metric | ID: OSS-REQ-0351} where ``The Observatory shall develop a metric to characterize the probability of each reported difference source being spurious''. The Difference Source Spurious Probability Metric has to satisfy performance requirements defined in 
\textit{the Difference Source Spuriousness Threshold - Transients | ID: OSS-REQ-0353} where
``There shall exist a spuriousness threshold $T$ for which the completeness and purity of selected difference sources are higher than $\texttt{transCompletenessMin}$ and $\texttt{transPurityMin}$, respectively, at the SNR detection threshold $\texttt{transSampleSNR}$. This requirement is to be interpreted as an average over the entire survey."
For Transients, the thresholds are:
\begin{itemize}
    \item $\texttt{transCompletenessMin}$: 90\%,
    \item $\texttt{transPurityMin}$: 95\%, 
    \item $\texttt{transSampleSNR}$: 6.
\end{itemize}
For Solar System Objects (\textit{ID: OSS-REQ-0354}), the thresholds are: 
\begin{itemize}
    \item $\texttt{mopsCompletenessMin}$: 99\%,
    \item $\texttt{mopsPurityMin}$: 50\%.
\end{itemize}

The LSST computational infrastructure at the time of development of this model and at the start of LSST only included CPUs; thus, the requirement, implicitly, is to conduct the entire AP analysis, including ML reliability, on CPUs.

\section{The LSST Machine Learning-reliability model} 
\label{sec:ML-reliability model}

To help meet Rubin's scientific and computational requirements (\autoref{sec:req-ML-reliability model}), we developed a light Convolutional Neural Network that takes as input the postage stamps: \tmpl, \sci, and \diff, as they are produced by the DIA Pipeline, and returns a reliability score, \rel, (a.k.a., \R -\B\ score), as a number between 0 and 1. This is a supervised machine learning model, a binary classifier where the labels for each triplet of postage stamps are either \R\ or \B. \tatiana{To avoid biasing the model against the \B\ class, all the datasets we build contain roughly equal numbers of \R\ and \B\ examples.}


\subsection{Model architecture and versioning}\label{sec:cnn}
\begin{figure}
    \centering
    \includegraphics[width=1\linewidth]{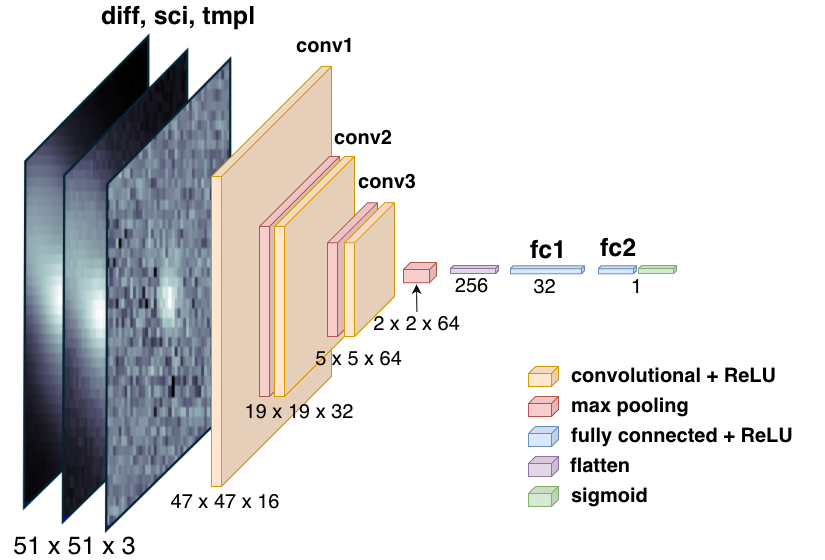}
    \caption{CNN architecture of the Machine Learning (ML) model that generates a reliability score for every \DiaSource{}. The input data are  \tmpl, \sci, and \diff{} image triplets, each of size 51$\times$51 pixels, centered on a source detected in the Difference Image Analysis (DIA). The input array has a shape of (3, 51, 51). The CNN has three convolutional layers and two fully connected layers. The last layer has an output size of 1, and the sigmoid function is used for the output layer to provide a probabilistic interpretation.}
    \label{fig:cnn_arch}
\end{figure}
We developed a relatively simple model: a Convolutional Neural Network with three convolutional layers and two fully connected layers. The convolutional layers have a 5×5 kernel size, with 16, 32, and 64 filters, respectively. A max-pooling layer of size 2 is applied at the end of each convolutional layer, followed
by a dropout layer of 0.4 to reduce overfitting. The last
fully connected layers have sizes of 32 and 1. The ReLU
activation function is used for the convolutional layers
and the first fully connected layer, while a sigmoid function is used for the output layer to provide a probabilistic interpretation. 

 The input data of the model consists of the \tmpl, \sci, and \diff\ image ``triplet'' cutouts. The cutouts are generated by extracting postage stamps of 51$\times$51 pixels centered on the DIA-detected sources and stacked to form an array of shape (3, 51, 51; see \autoref{fig:cnn_arch}). 
 The model is implemented using PyTorch \citep{paszke2019pytorch}. 
 
 While the model architecture remains the same, the set of model weights that generates the \rel\ has been updated three times as of June 2026. The weights are produced by training, retraining, or fine-tuning on different datasets. Each version of the reliability model is detailed in \autoref{tab:model_version} and \autoref{tab:model_version_cont}. By `fine-tuning' we refer to the practice of retraining a model starting the training from the weights set in previous models. All weights in the model were fine-tuned (no freezing).
 

This minimalist model allows us to meet Rubin's computational requirements, but we want to ensure that its simplicity has not caused a loss of performance. Thus, throughout our development and testing, we consistently check the model performance against state-of-the-art models. In particular, every version of our model was tested against, and found to match the performance of, the real/bogus classifier described in \citealt{inada2026transformer} \tatianagmh{(See \autoref{sec:v23})}, which demonstrated state-of-the-art performance on simulated and precursor datasets. 
Unlike our ML-reliability model, \tatianagmh{with an average prediction time of $(1.85 \pm 1.03)\times10^{-3}$ sec/prediction on CPUs}, this model's prediction time, \tatianagmh{being on average $(1.80 \pm 0.20)\times10^{-1}$ sec/prediction on CPUs}, makes its implementation in the LSST pipeline prohibitive within the delivery time requirements stated in \autoref{sec:req-ML-reliability model}. The higher computational time is due to the extensive use of the attention mechanism.
The model consists of six encoder-decoder blocks. The encoder is a localized-attention module that performs convolution, localized self-attention, and channel swap to extract features from each image in the triplet.\footnote{or in the pair, as \citealt{inada2026transformer} demonstrated performance on a \tmpl-\sci-\diff\ input as well as the \tmpl-\sci\ input).} \tatianagmh{Average prediction times were evaluated on a single compute node equipped with an AMD EPYC 7713 (milano partition) processor, restricted to 12 CPU cores (cpus-per-node=12), using a batch size of 1 for 1,000 \DiaSource{}. }

\begin{table*}[htb!]
    \centering
    \begin{tabular}{| p{3cm} | p{4cm} | p{5.5cm} |}
    \hline
        \multicolumn{1}{|p{3cm}|}{\textbf{Model version}} & \multicolumn{1}{|p{4cm}|}{\textbf{Butler collection name}}&
        \multicolumn{1}{|p{5.5cm}|}{\textbf{Training inputs}}
         \\ \hline
        \multicolumn{1}{|p{3cm}|}{0.1} &\multicolumn{1}{|p{4cm}|}{tac\_cnn\_comcam\_2025-02-18} &\multicolumn{1}{|p{5.5cm}|}{(DC2) + LSSTComCam injections}\\ \hline
        \multicolumn{1}{|p{3cm}|}{0.2} &\multicolumn{1}{|p{4cm}|}{tac\_cnn\_lsstcam\_2026-02-13}&\multicolumn{1}{|p{5.5cm}|}{(DC2 + LSSTComCam injections) + LSSTCam zooniverse} \\\hline
        \multicolumn{1}{|p{3cm}|}{0.3}&\multicolumn{1}{|p{5.3cm}|}{tac\_cnn\_lsstcam\_2026-02-26}&\multicolumn{1}{|p{5.5cm}|}{(DC2 + LSSTComCam injections) + LSSTCam zooniverse + LSSTComCam injections} \\ \hline
    \end{tabular}
    \caption{Model versions. Model \V1 represents the base model; versions \V2 and \V3 were obtained by fine-tuning the base model. The training inputs in parentheses are data used to train the base model; without parentheses, they were used to fine-tune the respective model.}
    \label{tab:model_version}
\end{table*}

\begin{table*}[htb!]
    \centering
    \begin{tabular}{|p{3cm}|p{3cm}|p{3.5cm}|p{2cm}|}
    \hline
        \multicolumn{1}{|p{3cm}|}{\textbf{Model version}} & \multicolumn{1}{|p{4cm}|}{\textbf{AP deployment date}} & \multicolumn{1}{|p{3.5cm}|}{\textbf{AP reliability cutoff}}&\multicolumn{1}{|p{2cm}|}{\textbf{DRP usage}} \\ \hline
        \multicolumn{1}{|p{3.5cm}|}{0.1} &\multicolumn{1}{|p{3cm}|}{September 2025}&\multicolumn{1}{|p{5cm}|}{0.1}&\multicolumn{1}{|p{2cm}|}{DP1 \& DP2} \\ \hline
        \multicolumn{1}{|p{3cm}|}{0.2} &\multicolumn{1}{|p{3cm}|}{18 February 2026}&\multicolumn{1}{|p{3.5cm}|}{0.1 before Feb 24, 2026 0.5 after Feb 24, 2026}&\multicolumn{1}{|p{2cm}|}{N/A} \\\hline
        \multicolumn{1}{|p{3cm}|}{0.3}&\multicolumn{1}{|p{3cm}|}{9 July 2026}&\multicolumn{1}{|p{3.5cm}|}{0.5}& \multicolumn{1}{|p{2cm}|}{N/A}\\\hline
    \end{tabular}
    \caption{Model version cont.ed. The AP reliability cutoff is implemented to mitigate the impact of high data volumes on APDB when generating alerts. The AP (Alert Production) and DRP Data Release Production) pipelines work independently; each one can use a different model version.}
    \label{tab:model_version_cont}
\end{table*}

\begin{table*}[htb!]
    \centering
    \begin{tabular}{|l|l|l|l|l|}
    \hline
    \textbf{Dataset}&\textbf{nature}&\textbf{sources}&\textbf{\R} &\textbf{\B}   \\ \hline
    DC2 &simulated images w/ injections &178,132 &89,066 &89,066  \\ 
    LSSTComCam &real images w/ injections &183,046 &91,523 &91,523 \\ 
    LSSTCam Zooniverse subjects &detections on real images &240,391&$\sim120,000$ &$\sim120,000$ \\ LSSTCam Zooniverse labels &detections on real images &16,506&8,236 &8,236 \\ 
    LSSTCam COSMOS (test only)  &real images w/ injections  & 26,148 & 8,813 &17,335 \\
    \V3 interpretability dataset (test only)  & detections and injections  & 1,295 & 595 &700 \\ \hline
    \end{tabular}
    \caption{Datasets used to train, validate, and test the Rubin ML-reliability models.
    The ``LSSTCam Zooniverse subjects'' dataset refers to the dataset uploaded to Zooniverse to obtain citizen-scientist classifications, while the ``LSSTCam Zooniverse'' dataset refers to the high-confidence label subset of classified Zooniverse data used for training and testing models \V2 and \V3.} 
    \label{tab:data_size}
\end{table*}

\section{Data and training strategy}\label{sec:data}
The ML-reliability model for Rubin Observatory has been created and deployed on LSST commissioning data ahead of the beginning of the survey (June 29th, 2026). In this section, we briefly describe the data and LSST imaging campaigns that supported the development of the model and the \rel.

\begin{figure*}
    \centering
\includegraphics[width=0.75\linewidth]{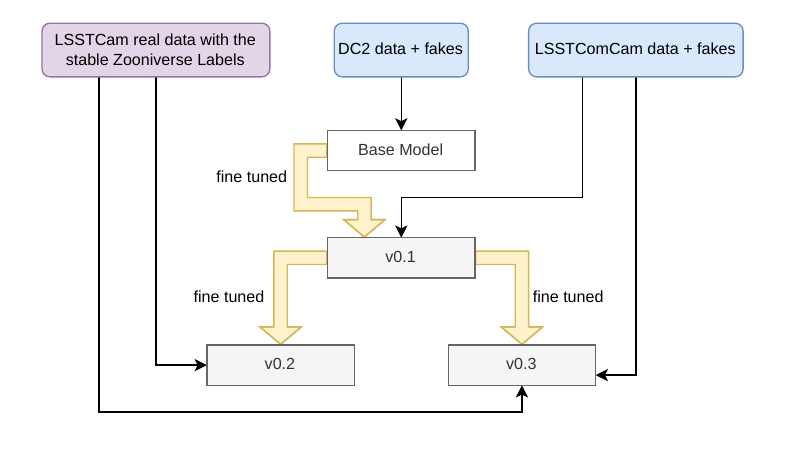}
    \caption{Summary of the data used and dependencies for each ML-reliability model version from \V1 to \V3.}
    \label{fig:diagram_versions}
\end{figure*}

It is important to note that the ML-reliability model has been built during the late phases of LSST commissioning. Even today, after the start of LSST, the system is undergoing extensive engineering and software improvements with consistently improving image quality. Thus, the data the model is trained on has been in constant evolution. In several iterations, we retrained the model, adjusting it every time to the most recent status of the telescope and data pipelines. For each model update, a specific dataset was used for training. Here, we describe the three datasets used for the three versions released as ML-reliability \V1-\V3 models.
In \autoref{fig:diagram_versions}, we summarize the dependencies of each model version and the data used for fine-tuning the specific version.  In \autoref{tab:data_size}, we describe the origin and composition of each dataset discussed below.

\subsection{Training data for model \V1: DC2 simulations and LSSTComCam injections}

The ML-reliability model was initially trained on synthetic data, with 89,066 \R\ and the same number of \B\ labels, extracted from the Data Challenge 2 simulations \cite[DC2,][]{2021arXiv210104855L}, plus random injections of stars onto the DC2 images (\ie{} PSFs at random locations without Galaxy associations) to increase the number of \R. Meanwhile, Rubin began observing with the LSST Commissioning Camera \cite[LSSTComCam,][]{10.71929/rubin/2561361, 10.1117/12.2630184}, and conducted seven weeks of engineering observations starting on 24 October 2024.

%

LSSTComCam was explicitly built to be as similar as possible to LSSTCam, the Rubin instrument that will conduct the LSST, except for a dramatically different field of view:  it is a smaller, fully functional version of LSSTCam, with only the central 144 megapixels raft of nine $4k \times 4k$ CCDs. 

Once the LSSTComCam data became available, the model was fine-tuned on a subset of these data containing 183,046 postage stamps with PSF injections. This fine-tuned model was the one used to generate \rel{} scores for both Data Preview 1 \cite[DP1,][]{RTN-095} and Data Preview 2 \citep[DP2,][]{RTN-111} and is tagged \V1. \tatiana{(See \V1 in \autoref{fig:diagram_versions}).}

\subsection{Training data for \V2 and \V3 models: LSSTCam and Zooniverse}

After the planned seven weeks of on-sky commissioning, LSSTComCam was decommissioned and replaced by LSSTCam as on-sky commissioning continued. The model was retrained (fine-tuned) to improve performance on commissioning LSSTCam data. 
\tatiana{The fine-tuning of \V2 relies entirely on real data - \ie{} no injection- and \R /\B\ labels obtained by the Zooniverse citizen scientists through the `Rubin Difference Detectives' project, while \V3 relies on both this real data and the fake injections.}
\tatiana{(See \V2 and \V3 in \autoref{fig:diagram_versions} to see data usage for training).}  Details of the Zooniverse project are explained in \autoref{sec:zooniverse}.
The \V2 model was used in the AP pipeline and for the production of alerts until the beginning of July. Since July 9, 2026, \V3 has been used for the production of alerts. 

\begin{figure*}[htbp]
    \centering
    \includegraphics[width=0.8\linewidth]{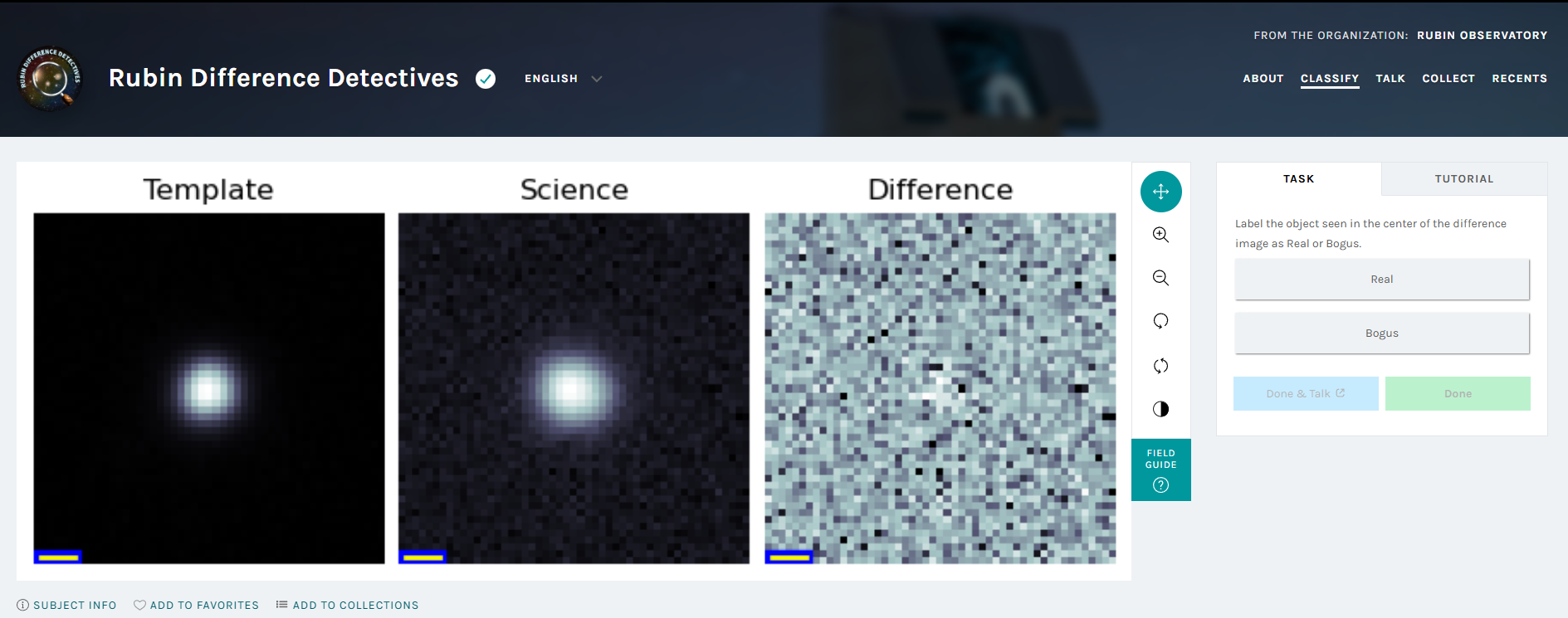}
    \caption{Zooniverse interface of the Rubin Difference Detectives project. The volunteers were shown a subject, which is an image with the \tmpl, \sci, and the \diff{} postage stamps, and they were asked to select whether the source detected in the \diff{} image is real or bogus.}
    \label{fig:zooniverse_screenshot}
\end{figure*}

\subsection{Data for the Zooniverse project}
To build the Zooniverse dataset, we need a somewhat balanced split between \R\ and \B\ labels while retaining the stochasticity in the choice of detections, despite the intrinsically higher frequency of \B\ in the DIA detections (see \autoref{sec:intro}). We cross-matched 
DIA detections in LSSTCam data with the following catalogs of variable stars and transients:  TNS \citep{tns_cite}, Gaia \citep{rimoldini2023gaia}, and  Rubin Solar System catalogs. 
The cross-match was performed by selecting sources \tatianagmh{within}  $1.0''$ of the detection in each respective catalog. If a \DiaSource{} appears in more than one catalog, it is associated with the catalog with the smallest number of matches (\eg{} a source in both TNS and Gaia would be included as a TNS source). 
When more than one \DiaSource{} matches the same catalog entry, we kept all associated sources.
The distribution of the \DiaSource{}s per catalog is described in \autoref{tab:list_data}. The cross-matched sources are labeled \texttt{tns\_}, \texttt{gaia\_}, and \texttt{ss\_} respectively, with suffix \texttt{ap, drp33, drp37}, depending on the Rubin pipeline used to process the underlying LSST detections.

Additionally, we leveraged the existing ML-reliability model and included DIA detections with labels generated by the \V1 ML-reliability model and score between $0.5 \leq \rel \leq 0.9$  (this subset is tagged \texttt{reliability\_cuts}) as well as detections associated with \DiaSource{}s with  $\texttt{extendedness=1}$ in the Extended Chandra Deep Field South and Euclid Deep Field South  \citep[ECDFS and EDFS, respectively,][]{10.71929/rubin/2570308}; these sources are labeled \texttt{rel\_cuts\_drp33\_gt\_05\_lt\_09} and \texttt{galaxy\_ddf}, respectively, in \autoref{tab:list_data}. 

Generally, our expectation in sourcing these data was that the \texttt{ss} subset be composed of \R{} to a high purity, while the \texttt{gaia} would contain both detections of source variability and, perhaps primarily given the short timeline of data collection, subtraction artifacts.  The \texttt{galaxy} should generally be \B; \texttt{tns} sources are expected to be mixed, as while there may be an active transient in the DIA detection, the background may be complex and the transient may have faded; and the sources selected from application of the \V1 ML-reliability model should also be a mix. We end up with a dataset of 240,391 subjects that is expected to be close to balanced in the \R / \B\  distribution. 
From these data, we construct a 16,506 high-confidence labels dataset that is used for training models \V2 and \V3. The selection of high-confidence classifications by the Zooniverse volunteers is described in \autoref{sec:zooniverse}.

\subsection{Additional test data to improve model performance assessments}\label{sec:data-additional}

To further assess the model performance for models \V1 and \V2, we used a dataset with 26,148 \DiaSource{}s from LSSTCam, where half were detected fake injections, and half were other detections in the COSMOS field, which we hereafter refer to as `COSMOS injections'. This dataset is completely separate and generated independently of the training dataset (\autoref{tab:list_data}). 

Finally, we construct an additional dataset to assess the interpretability of \V3 model: a small new post-\V3 release dataset comprising \DiaSource{} sources cross-matched with known active galactic nuclei (AGNs) reported in \cite{oh2015new}\footnote{\url{https://cdsarc.cds.unistra.fr/ftp/J/ApJS/219/1/}}, and variable stars reported by the Catalina Survey
Data Release 2 \citep[CSDR2]{drake2009first}\footnote{\url{http://nesssi.cacr.caltech.edu/DataRelease/CSDR2.html}} in \cite{drake2013probing, drake2014catalina, torrealba2015discovery, drake2017catalina}, randomly selected sources and fakes in the COSMOS field, and supplemented by randomly selected sources from LSSTCam detections. All sources used here were visually inspected and labeled; the final dataset contained 1,295 labeled sources.

\begin{table*}
\footnotesize
    \centering
    \begin{tabular}{|c|c|c|c|c|c|}
    \hline
        \textbf{Name} & \textbf{handle}&\textbf{\# sources} & \textbf{Pipeline} & \textbf{Type}  \\ \hline
        \texttt{gaia\_drp37} &\texttt{gaia}& 89,410 & DRP 2025\_37 &Gaia match\\\hline
        
        \texttt{galaxy\_ddf} & \texttt{galaxy}&10,932 & AP & Galaxy match (extendedness=1) \\ \hline
        \texttt{rel\_cuts\_drp33\_gt\_05\_lt\_09} & \texttt{reliability\_cuts}&49,933 & DRP 2025\_33 &reliability cut\\\hline
        
        \texttt{ss\_drp37} &\texttt{ss}&88,058 &DRP 2025\_37 & Solar System match \\ \hline
        \texttt{tns\_ap} & \texttt{tns}&219 & AP &TNS match\\\hline
        
        \texttt{tns\_drp33} &\texttt{tns}&855 & DRP 2025\_33 &TNS match\\\hline
        \texttt{tns\_drp37} &\texttt{tns}&984 & DRP 2025\_37 &TNS match\\\hline
        
    \end{tabular}
    \caption{Description of the \DiaSource{}s extracted from the Alert Production (AP) and the Data Release Processing (DRP) data by cross-matching with Gaia and TNS catalogs, with the internal Solar System Catalogs, with the sources with parameter \texttt{extendedness=1} given by LSST source catalogs, and detections that received a $0.5<\rel<0.9$  score from the \V1 model. `Handle' refers to the shorthand label by which these sets will be referred to throughout the rest of this manuscript. `Pipeline' refers to which pipeline, either the AP or DRP, was used to process the data.}
    \label{tab:list_data}
\end{table*}

\section{Rubin Difference Detectives: Zooniverse Citizen Science Project}\label{sec:zooniverse}

Rubin Difference Detectives was launched on November 11th, 2025, with 240,391 \DiaSource{}s (a ``subject'' in Zooniverse terms) for the Zooniverse citizen scientists to label. 


The subjects given to the citizen scientists were images composed of three postage stamps of size 51$\times$51: \tmpl, \sci, and \diff\ images, the DIA pixel output for each detected source. Volunteers were asked to perform the following task: \textit{Label the object seen in the center of the \diff\ image as \R\ or \B }; no skip option was provided. \autoref{fig:zooniverse_screenshot} shows how the image, the task, and the answer options were presented to the volunteers. 

\begin{figure*}
   \centering
   \includegraphics[width=0.75\linewidth]{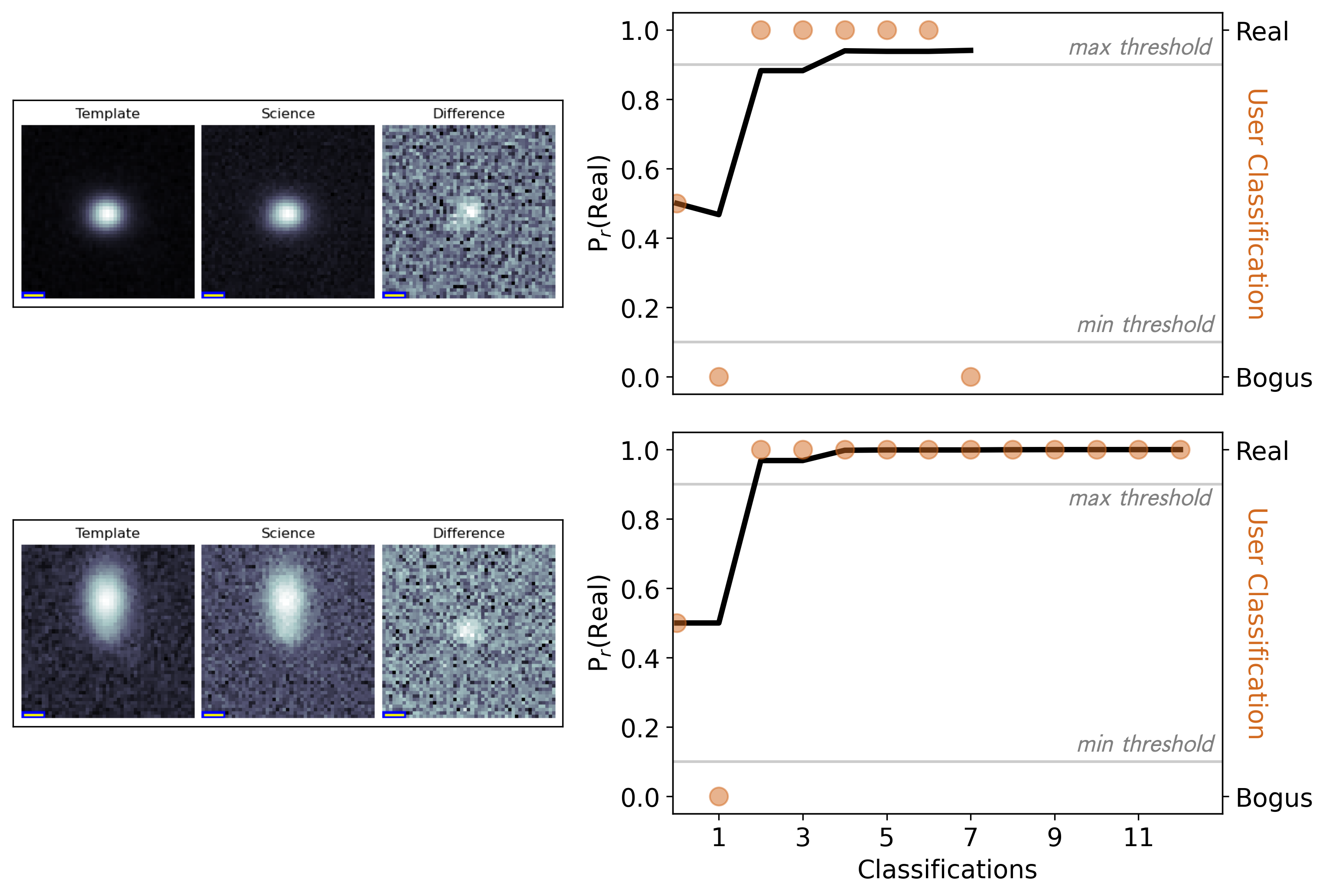}

    \includegraphics[width=0.75\linewidth]{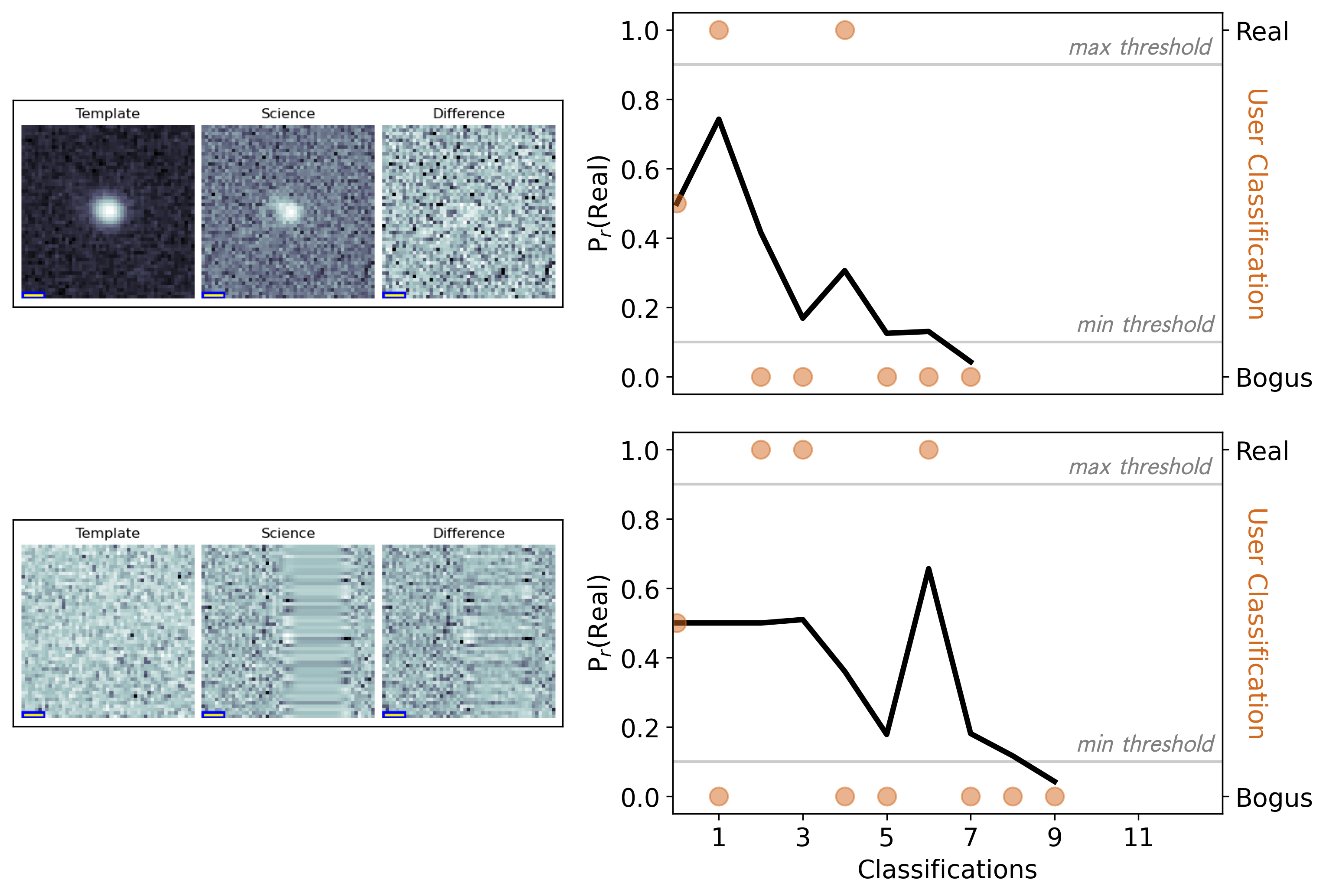}
    \caption{Posterior classification probabilities for the Zooniverse Rubin Difference Detectives project. The image triplet, as seen by the volunteer, is shown in each case. The black curve corresponds to the posterior $\text{Pr}($R$)$ evolution after each classification, and the light orange points correspond to the classification answer for the source: 1 for \R\ and 0 for \B . {\it Top two plots}: Two examples of \DiaSource{}s seen by different Zooniverse volunteers whose final classification was \R. {\it Bottom two plots}: Two examples of \DiaSource{}s seen by different Zooniverse volunteers whose final classification was \B. The thresholds to meet the stability criterion described in \autoref{sec:bayesian} are marked by gray lines. Note that neither of the \B\ examples meet the stability criterion. Each classification has a different impact on the result, depending on that volunteer's prior.  Note that our retirement criterion set the maximum number of classifications to seven; however, $\sim100$ subjects were set to never retire and were classified more times (including the examples given to the volunteers for training purposes).}
\label{fig:posterior_examples}
\end{figure*}
For a subject to be ``retired'', meaning volunteers can no longer see it and labels are no longer collected, it first had to have been classified as either \R\ or \B\ by two different volunteers in agreement. If this initial condition was not met, the subject was instead retired after having been classified by seven different volunteers. 

The following section describes how the classifications given to a \DiaSource{} were used to determine the final \R\ or \B\ label, which, in the end, corresponded to the ground truth labels to train the ML-reliability model.

\subsection{Bayesian analysis of the Zooniverse classifications}\label{sec:bayesian}

The methodology we used to understand the classifications made by the volunteers and estimate the \R /\B\ classifier performance of the Rubin Difference Detectives project was a modification of the algorithm defined and implemented in \cite{marshall2016space}. 
Following this work, we established the probability of the \DiaSource{} being a \R\ astrophysical object $\text{Pr}(\R )$ in a Bayesian framework. 
Their probabilistic methodology relied on understanding how the volunteers responded to a reference data set (subjects where the ground truth was known) and thus building a prior for each user. The probabilistic classifier is explained in great detail in \cite{marshall2016space}. We refer the reader to their paper. Here we describe in brief our adaptation.

While \cite{marshall2016space} used simulations as ground truth, we had a few expert-labeled subsets of the Rubin Difference Detectives that we could use as reference, or ground truth. 
Our reference dataset was composed of:

\begin{itemize}
    
 \item  \DiaSource{}s classified by the Rubin-ML-reliability team, referred to as Rubin hereafter (8,956  labels of which \R : 3,805 and \B : 5,151);
 \item \DiaSource{} classified by 8 experts from the University of Oxford, referred to as `Oxford' throughout. This set and the labeling strategies of the Oxford team are described in detail in Weston et al. (in preparation), together with an analysis of the systematics in Zooniverse volunteers' responses;
 \item both Oxford and Rubin used together provide 20,261 labels, of which \R : 8,576, \B : 11,686. 

 \end{itemize}

To implement a model that includes a prior based on agreement with the reference set, we were forced to only consider volunteers who provided labels for at least one subject in the reference set. At the time of training model version \V2, out of 3,750 volunteers, 2,476 encountered a \DiaSource{} from the Rubin reference dataset (2,792 when considering both reference Rubin and Oxford). 

Here, we provide a summary of how the probabilistic classifier works when applied to the \R /\B\ task:

\begin{enumerate}
    \item For each volunteer $k$, a confusion matrix that represents the volunteer's performance with the reference set is created:
    \begin{equation} \label{eq:cm_raw}
    \text{CM}_{k,t} = 
    \begin{pmatrix}
    \text{Pr}(\text{`}R\text{'}|B,d_k^t) & \text{Pr}(\text{`}R \text{'}|R,d_k^t)\\
     \text{Pr}(\text{`}B\text{'}|B,d_k^t) & \text{Pr}(\text{`}B \text{'}|R,d_k^t)
    \end{pmatrix}
    \end{equation}

    Where we shortened \R\ to $R$ and \B\ to $B$ for readability; quantities in quotes represent the classification provided by the volunteer, without quotes the ground truth.
    The anti-diagonal is the probability that the volunteer is correct in their classification.
    \item The confusion matrix is updated every time the volunteers provide a classification to the training set. $d^t_k$ in \autoref{eq:cm_raw} is the set of instances in the reference data that volunteer $k$ has classified up to this moment in time $t$ (where the passage of time is marked by each new classification).
    \item The posterior probability of the subject being \R, $Pr(R)$, is calculated using all the classifications given by different volunteers to that subject. 
\end{enumerate}

Generally,
\begin{align*}
    \text{Pr}(\text{`X'}|\text{X},d^t_k) = \frac{N_{\text{X'}}}{N_\text{X}},
\end{align*}
where X is the true label, `X' the classification provided, $N_{\text{X}'}$ is the number of times the volunteer is correct, and $N_{\text{X}}$ is the number of training \DiaSource{}s the volunteer classified for class $X$. The confusion matrix is then:

\begin{equation}\label{eq:cm_express}
\text{CM}_{k} =
\begin{pmatrix}
1-\frac{N_{\texttt{`}B\texttt{'}}}{N_{B}}& \frac{N_{\text{`}R\texttt{'}}}{N_{R}}\\
\frac{N_{\text{`}B\texttt{'}}}{N_{B}} & 1-\frac{N_{\text{`}R\texttt{'}}}{N_{R}}
\end{pmatrix}
\end{equation}

As with any other automatic classifier, the reference data set was used to teach the algorithm. In this case, we use it to build each volunteer's confusion matrix, which can now be used to determine the probability of any \DiaSource{} classified by the volunteer being real, $\text{Pr}(R)$. At classification $t$, $\text{Pr}(R )_t$ is calculated following Bayes' Theorem; the probability is updated after each classification. The posterior, given a classification (\text{`C'} $\in$ \{\R , \B \}) by volunteer $k'$ at time $t$, is then:

\begin{equation} \label{eq:bayes2}
\begin{aligned}
&\text{Pr}(R | \text{`C'}_{k'}, d^t_{k'})=\\
&\frac{\text{Pr}(\text{`C'}_{k'}|R,d^t_{k'}) \cdot \text{Pr}(R)_{t-1}
}{\text{Pr}(\text{`C'}_{k'}|R,d^t_{k'}) \cdot \text{Pr}(R)_{t-1} + \text{Pr}(\text{`C'}_{k'}|B,d^t_{k'}) \cdot \text{Pr}(B)_{t-1}},
\end{aligned}
\end{equation}
each term corresponds to an element of the confusion matrix in \autoref{eq:cm_raw}.

The \DiaSource{} initial probability is set to $\text{Pr}($R$) =  0.5$, as we believe we have assembled a balanced dataset (\autoref{sec:data}), which defines the initial prior; then the prior is updated into a posterior using \autoref{eq:bayes2} at the first classification, and subsequently updated until all the classifications given to the \DiaSource{} were included. 

\begin{figure}[tb!]
    \centering
\includegraphics[width=1\linewidth]{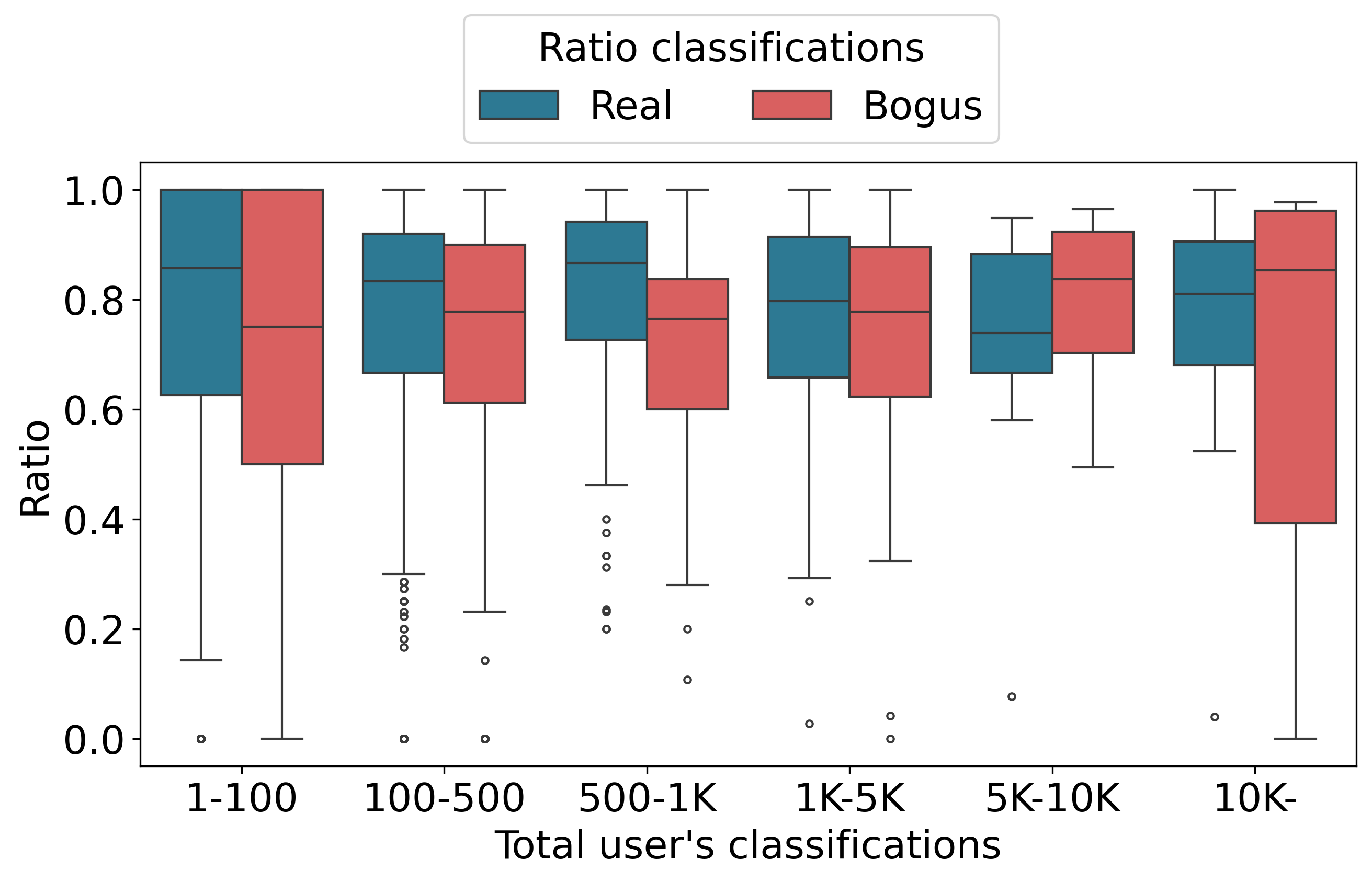}
    \caption{Fraction of correct \R\ and correct
    \B\ classifications obtained by comparing Zooniverse volunteer classification and reference labels (perfect agreement with the reference label would lead to a ratio of 1), as a function of total classifications made by the user. 
    The larger ratio distribution for the 1-100 and $>$10K user labels is due to small-number statistics.
    There are some outliers where the volunteers are very optimistic and classify everything as \R, or very pessimistic and classify everything as \B.  Those users could be discarded, but in the Bayesian framework described in \autoref{sec:bayesian}, the impact of their labels is naturally suppressed.}
    \label{fig:tptn_ratio_users}
\end{figure}

Because the number of labels is typically much smaller in `Rubin Difference Detectives' compared to the `Space Warps' project that inspired \cite{marshall2016space}, we implement the following modifications: 
\begin{itemize}
\item{We set a minimum threshold of 0.05 and a maximum threshold of 0.95 for the participants' Bayesian prior, as derived from \autoref{eq:bayes2} at $t-1$, to avoid collapse of the posterior (\eg{} if a volunteer only labeled one reference source, their prior would be 0 or 1, causing the posterior to collapse to the same value);}
\item{We implement a stability criterion to accept a subject's label as described below.}
\end{itemize}

Since the $\text{Pr}($R$)$ per \DiaSource{} returned a float between 0 and 1, to determine the final binary classification ($R$ = 1 or $B$ = 0), we defined two different scenarios. 
\begin{enumerate}
    \item \textit{stable set}: A source is considered stable if (1) the probability of being \R , $\text{Pr}($R$)$, meets a threshold ($\geq 0.90$ for \R , $\leq 0.10$ for \B ) and (2) this condition holds for at least the last three classifications.
    \item \textit{unstable set}: Only the threshold condition applies, without the stability criterion.
\end{enumerate}

Since, based on the initial criteria for retirement, subjects would be retired if the first two classifications were consistent, these subjects cannot meet the stability criterion. 

\subsection{Results from the Zooniverse classifications analysis}

The posterior was estimated for all \DiaSource{}s observed by a volunteer for which seven or more classifications were available, including the reference set (\autoref{sec:bayesian}). In total, the posterior was determined for 98,906 \DiaSource{}s (reference set $B$) and 99,246 (reference set $A$). Some examples are shown in \autoref{fig:posterior_examples}.


In \autoref{fig:tptn_ratio_users}, we showed the volunteers' ratio of \R\ (\B ) classifications per \R\ (\B ) label classified. 
In general, there is no trend indicating that the more a volunteer contributes, the better the agreement with reference labels; this is consistent with the conclusions in Weston et al. (in preparation). 
The \R\ and \B\ fractions are similar, indicating that 
there is no bias toward one class.

\begin{figure}[htb!]
    \centering
\includegraphics[width=1\linewidth]{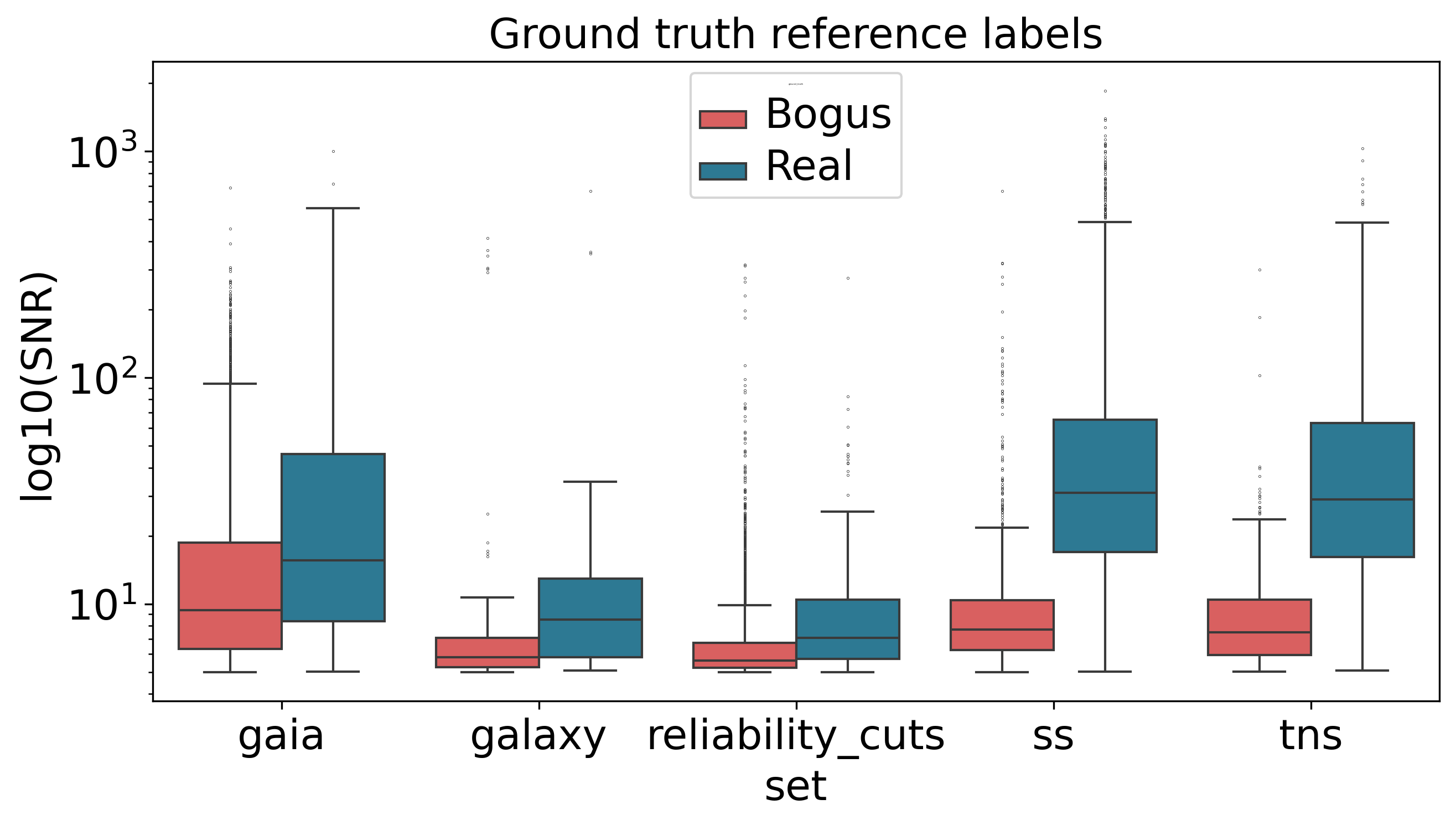}
    \caption{Signal-to-Noise Ratio (SNR) distribution for each source in the respective catalogs for \DiaSource{}s labeled by experts as \R\ (blue) or \B\ (red).}
    \label{fig:gt_snr_byset}
\end{figure}

The distribution of \R /\B\ for the reference data changes depending on the type of source (\texttt{gaia}, \texttt{galaxy}, \texttt{reliability\_cuts}, \texttt{ss}, or \texttt{tns}; see \autoref{tab:list_data}), and it is also related to the Signal-to-Noise Ratio (SNR) of the \DiaSource{}. Visual inspection of some \DiaSource{}s labeled by experts (\autoref{fig:gt_snr_byset}) showed that low SNR tends to be classified as \B ,  regardless of the type of source. \tatianagmh{We note here that low SNR detection can be partially due to noise fluctuations. In \cite{jones2018large}, it is reported that for a 5$\sigma$ threshold, it is expected that the LSST will detect 59 false detection/square degree, representing $\sim600$ false detection/square degree per visit (for the whole LSST's field-of-view), due to background fluctuations.}

\begin{figure}[ht!]
   \centering
\includegraphics[width=1\linewidth]{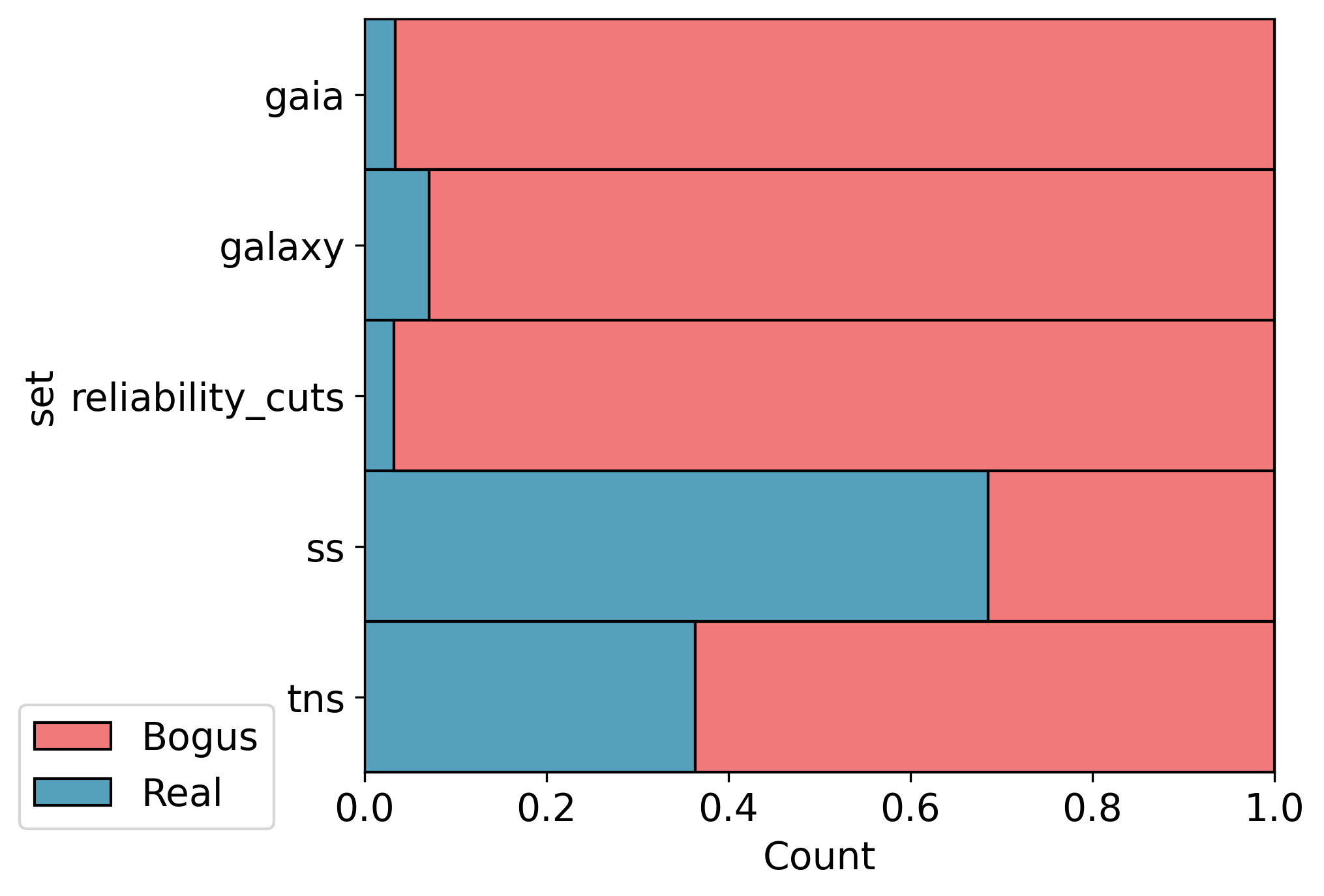}
    \caption{Distribution of \R\ and \B\ as labeled via the Rubin Difference Detectives Zooniverse project for data used for training/validation/testing of the ML-reliability model \V2 and \V3. The data is grouped as in \autoref{tab:list_data}. 
    Almost 80\% of the \R\ labels correspond to Solar System objects (\texttt{ss}), 10\% correspond to variable objects matched with the Gaia catalog, and the other 10\% are distributed between transients (TNS catalog), objects with extendedness = 1 (\texttt{galaxy}), and \R\ found by the \V1 model (\texttt{reliability\_cuts}). On the other hand, almost 60\% of the \B\ objects correspond to matches with the Gaia catalog, which we find are mainly due to bad subtractions; 25\% correspond to DP1 false positives (\texttt{reliability\_cuts}), and the remaining 15\% correspond to artifacts in the Solar System objects (\texttt{ss}), objects with extendedness = 1 (\texttt{galaxy}), and a few artifacts from matches with the TNS catalog. }
\label{fig:posterior_byset}
\end{figure}


The breakdown of labels obtained from the analysis described in \autoref{sec:bayesian} to the Zooniverse labels is shown in \autoref{tab:total_data_zoo_analysis}.
\begin{table}[htb!]
    \centering
    \begin{tabular}{|c|c|c|c|}
    \hline
       \textbf{Scenario}  & \textbf{Total \R } & \textbf{Total \B } & \textbf{Reference Data} \\ \hline
       
        stable & 8,236 & 40,402& Rubin\\ \hline
        unstable & 25,218& 53,024& Rubin\\ \hline
        \hline \hline
        stable & 8,025 & 46,124 & Oxford and Rubin\\ \hline
        unstable & 23,889& 57,570& Oxford and Rubin\\ \hline
    \end{tabular}
    \caption{Final count of \R\ and \B\ obtained after determining the posterior probability of the source being \R\ given the classifications provided by the Zooniverse volunteers following the criteria described in \autoref{sec:bayesian}. The reference datasets are also described in \autoref{sec:bayesian}.}
    \label{tab:total_data_zoo_analysis}
\end{table}

The distribution of the Zooniverse-labeled \R\ and \B\ \DiaSource{}s by data origin is shown in \autoref{fig:posterior_byset}.

The total number of \R\ and \B\ labels after the classification analysis is highly imbalanced; for the purpose of training a binary classification machine learning model, the data sets should be balanced between classes to avoid inducing a bias. The model performance results shared hereafter are based on a balanced data set, produced by subsampling the classifications in \autoref{tab:total_data_zoo_analysis}. \tatianagmh{All \R\ sources are used, and the same number of \B\ are randomly selected.}

The construction of the ground truth labels for fine-tuning the \V2 and \V3 models relied on the Zooniverse analysis obtained by only considering the Rubin reference dataset (see \autoref{tab:total_data_zoo_analysis}). Additionally, only detections with high-confidence labels (stable) were used. In total, 13,178 sources were used to fine-tune the \V2 and \V3 models: 6,630 \R\ and 6,548 \B .  1,647 were used to validate, and another 1,647 to test the model. Given the small size of the training dataset, in addition to the original images, two augmentations (vertical and horizontal flipping) were added to the training stamps. For \V2, the fine-tuning relies 100\% on the Zooniverse data.
For \V3, a fraction of the dataset used for \V1 (LSSTComCam fakes) was also used. 

Together, the citizen science labels and the probabilistic approach introduced in \cite{marshall2016space} for analyzing them are a powerful tool to acquire a large amount of high-quality labels; however, a large reference dataset, where the ground truth is \emph{known}, is necessary to exploit this powerful method. For the analysis presented here, Rubin experts had provided the initial labels; however, this approach does not scale for larger amounts of data and over time. Future rounds of Rubin Difference Detectives will ingest fakes, leading to a larger reference dataset that will be large enough to compare against all the volunteers' classifications. Simulations will act as an expert.



\section{Model performance}\label{sec:performance}
In the sections below, we will report the performance of each version and indicate why a new version was deployed.
\begin{figure}[t!]
    \centering \includegraphics[width=1\linewidth]{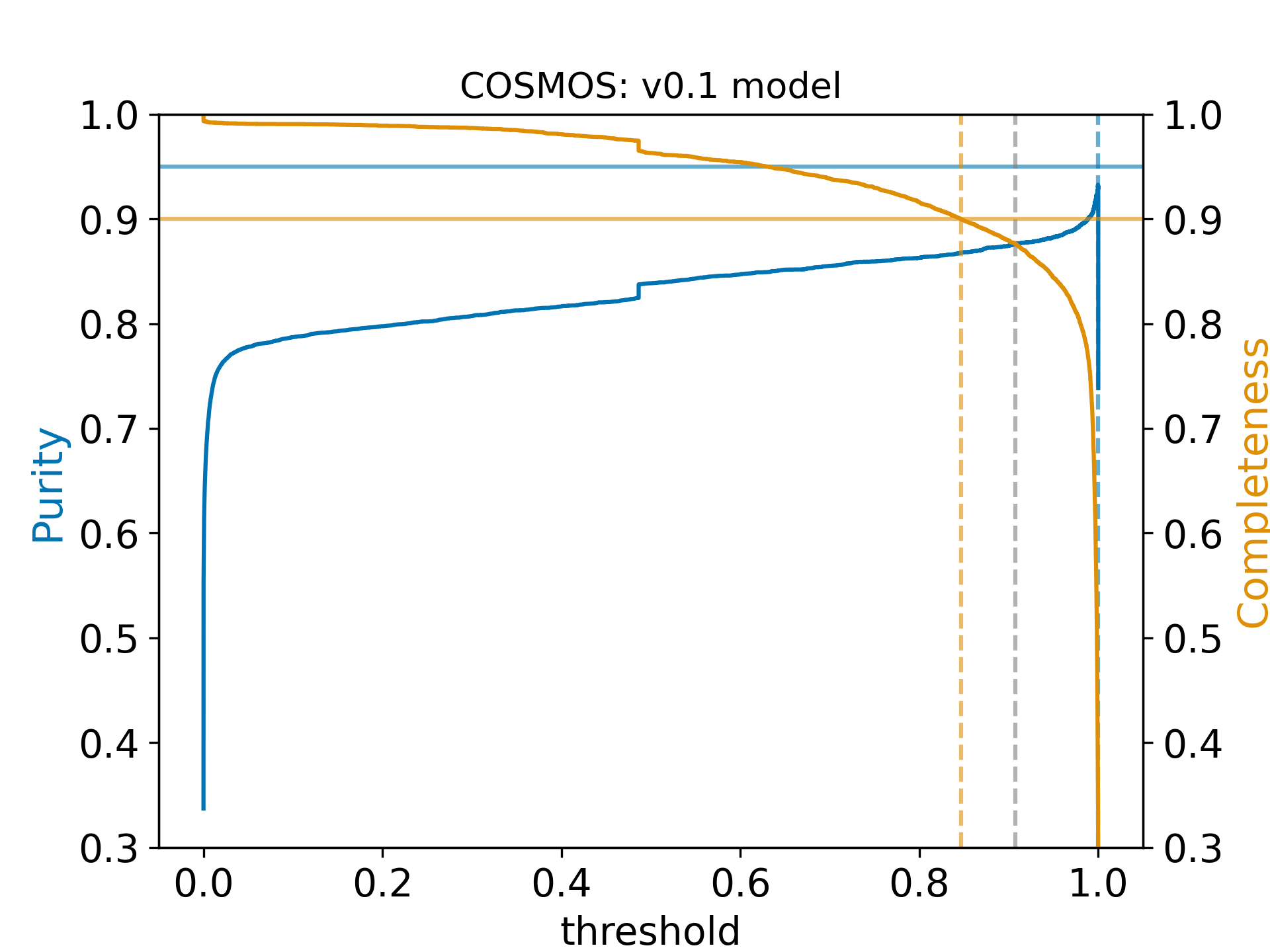}
    \caption{Performance of the \V1 model (purity and completeness curves) on fake sources injected into the COSMOS field LSSTCam images. \tatianagmh{Vertical dashed lines indicate the different} thresholds where the model meets requirements (see \autoref{sec:req-ML-reliability model}): \tatianagmh{In orange, completeness=90\% with a threshold of 0.846, and in blue, purity=95\% (or the highest purity if 95\% cannot be reached) with a threshold of 1.000. The intersection of purity and completeness is shown in vertical grey line, with a value of 0.907.}}
    \label{fig:cosmos_dp1}
\end{figure}

\begin{figure}[hb!]
    \centering
\includegraphics[width=1\linewidth]{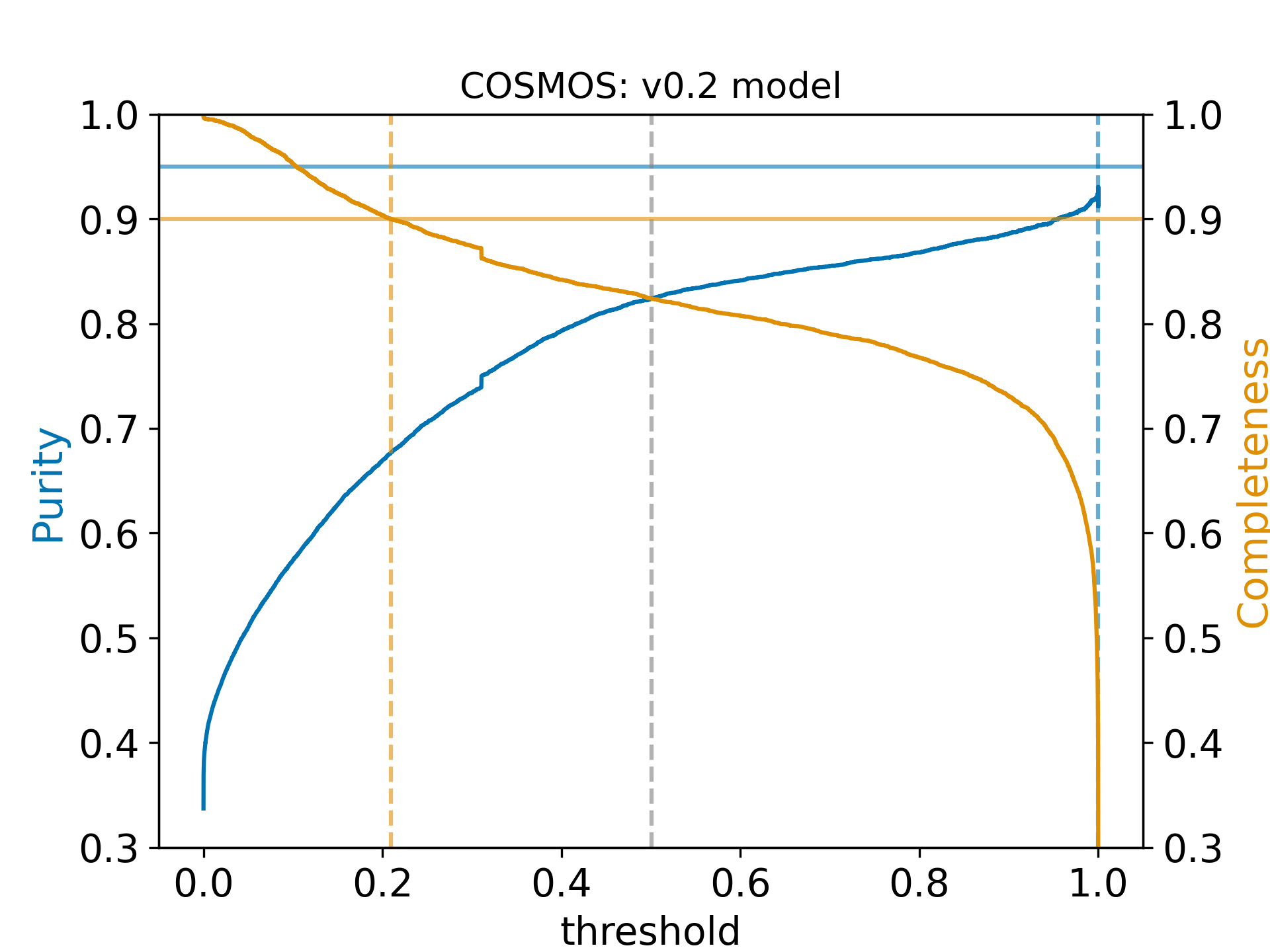}
    \caption{Performance of the \V2 model (purity and completeness curves) on fake sources injected into the COSMOS field LSSTCam images. See  \autoref{fig:cosmos_dp1} for a description of the plot design. \tatianagmh{Minimum completeness and purity are reached at thresholds 0.209 and 1.000, respectively. Intersection occurs at 0.501.}}
    \label{fig:cosmos_v02}
\end{figure}
\subsection{\V1}
\begin{figure*}[htb!]
   \centering
   \includegraphics[width=0.45\linewidth]{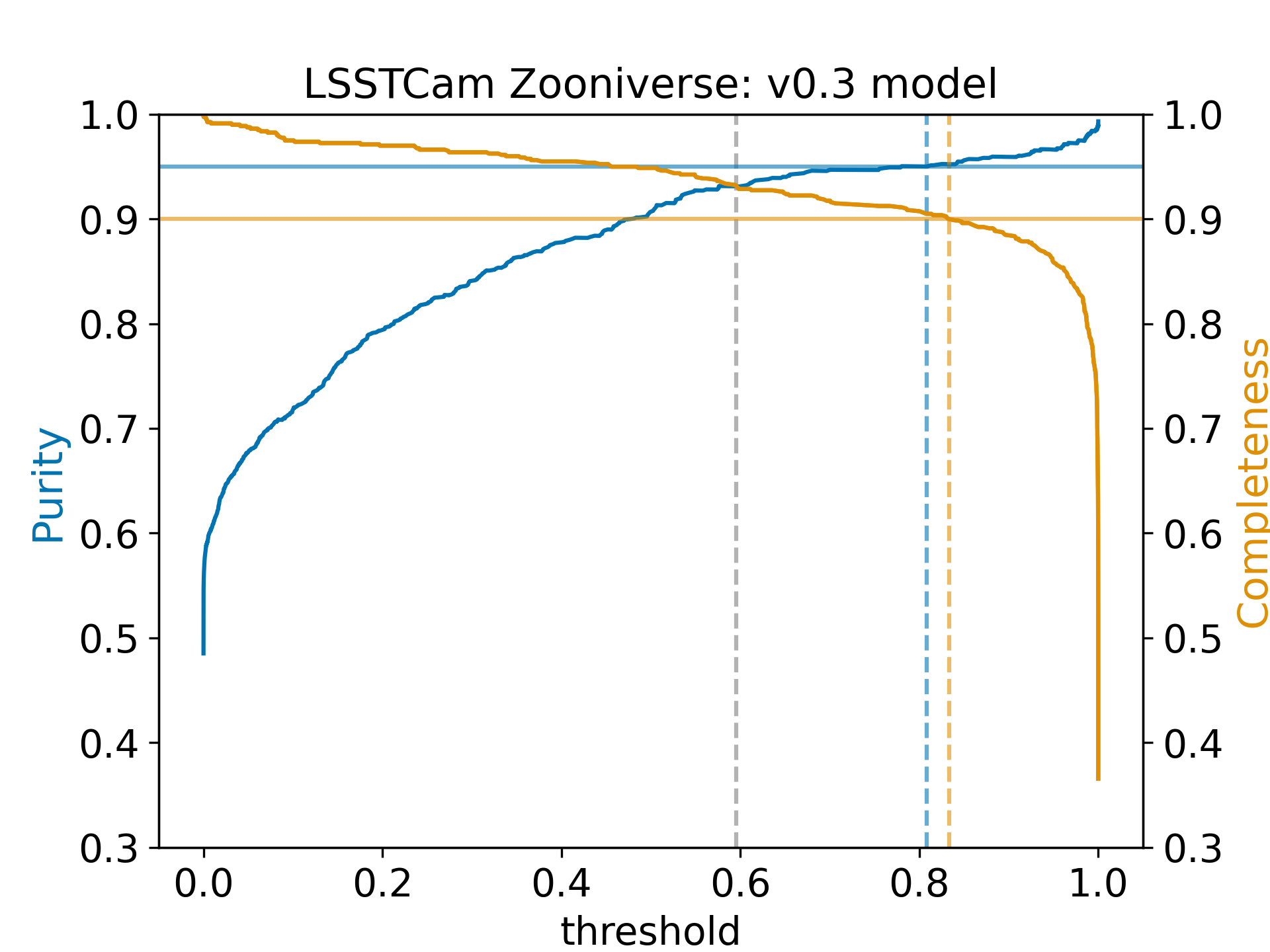}
    \includegraphics[width=0.45\linewidth]{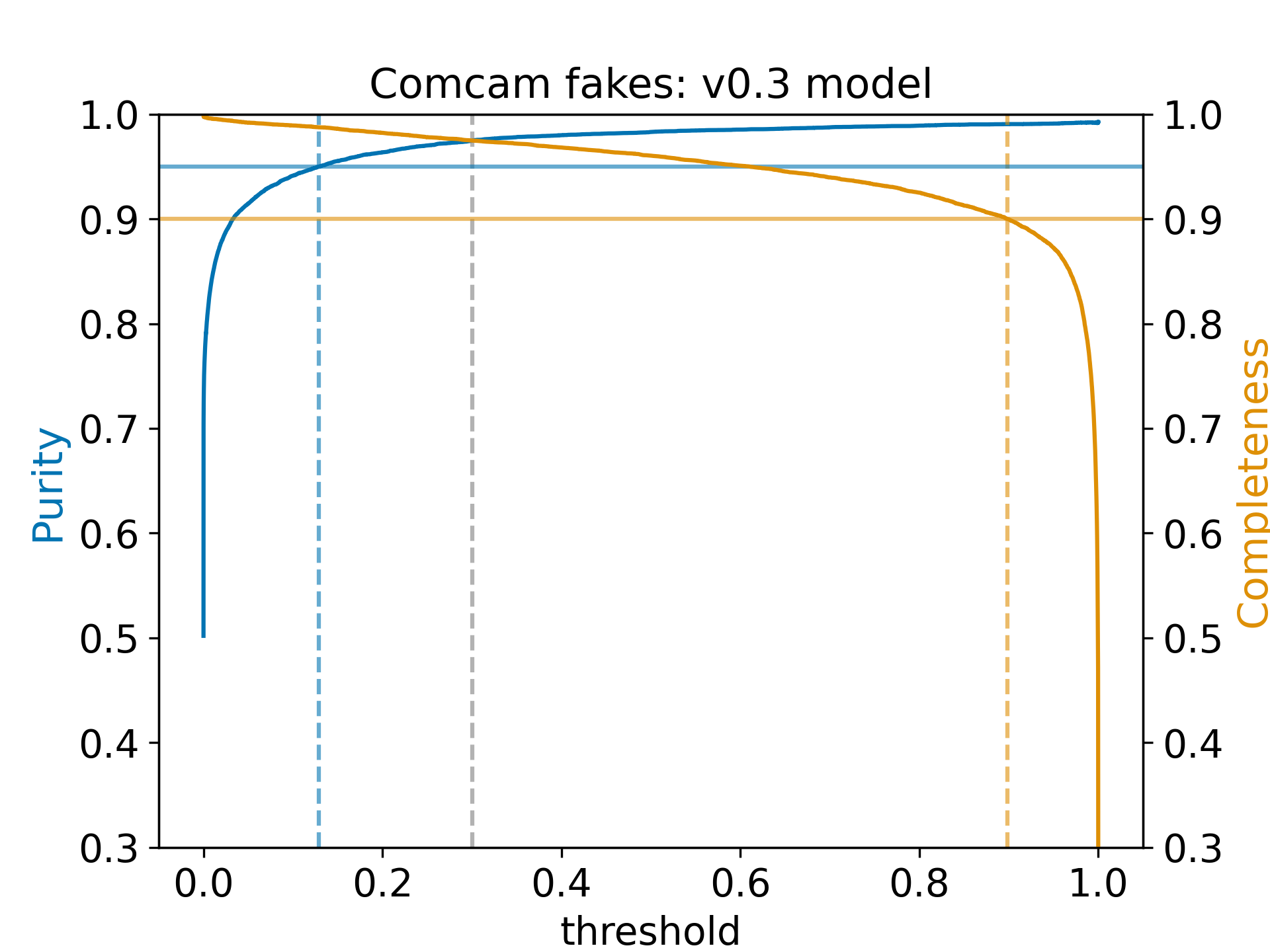}
    \caption{Performance of the \V3 model (purity and completeness curves). \textit{Left}: For the test data without fake injections (Zooniverse labels), at a threshold of $\rel=0.596$, the purity (precision) and completeness (recall) are both 93.1\%. \tatianagmh{Minimun completeness and purity are reached at thresholds 0.833 and 0.808.} \textit{Right}: For the LSSTComCam fakes test data, at a threshold of $\rel=0.301$, the purity (precision) and completeness (recall) are both 97.5\%. \tatianagmh{Minimun completeness and purity are reached at thresholds 0.899 and 0.129.} Users can choose their own \rel\ threshold to trade off completeness {\it vs.} purity.}
\label{fig:dp2_performance}
\end{figure*}
The base model achieved a purity of 98.90\% and completeness of 97.00\% on the DC2 hold-out test dataset. 

On an LSSTComCam test set, where
\R{} are comprised entirely of injections, the \V1 model achieved an accuracy of 98.06\%, purity
of 97.87\%, and completeness of 98.27\% (assuming a $\rel\geq0.5$ threshold for \R\ classification). 
Thus, in the first model iteration, we met the requirements described in \autoref{sec:req-ML-reliability model} easily by training and testing on synthetic transients. 

Moving on to LSSTCam, the performance of \V1 on the LSSTCam COSMOS injection dataset measured a purity and completeness of 87\%   achieved at a threshold of \rel=0.907 (\autoref{fig:cosmos_dp1}).

\begin{table}[ht]
\centering
\begin{tabular}{|c|c|c|c|}
\hline
\textbf{Type} & \textbf{True} & \textbf{False} & \textbf{Total} \\ 
& \textbf{Positives} & \textbf{Negatives} & \textbf{Objects} \\ 
\hline
SS & 93.5\% & 6.5\% & 5988 \\
Transients & 73.7\% & 26.3\% & 99 \\
Variables & 3.5\% & 96.5\% & 316 \\
\hline
\end{tabular}
\caption{ML-reliabiliy model \V1: Classification Results for Solar System, Transients, and Variable stars.}
\label{tab:classification_results_dp1}
\end{table}
    
\tatianagmh{However, when we deployed the \V1 model for inference on real data from DP1, its performance fell short, particularly on variable stars. As reported in \cite[DP1]{RTN-095} and detailed in \autoref{tab:classification_results_dp1}, we evaluated the model on real LSSTComCam detections, constructed by cross-matching \DiaSource{}s as described in \autoref{sec:zooniverse}. At a \rel\ threshold of 0.5, the model achieved high purity and completeness (94\%) on Solar System detections. On transient detections, however, completeness fell to only $\sim75\%$, and for variable stars it dropped to very low values.} Solar System detections are not associated with either extended or point sources; thus, they are most similar to the field injection in our synthetic data. Conversely, transients and variables are generally associated with underlying sources. In particular, since variable stars were not included in the training dataset and they have specific complexities for DIA in the subtraction of a PSF from an existing PSF, it is to be expected that the model would not perform well on this class. This motivated the development of the Zooniverse project.


\subsection{\V2 and \V3}\label{sec:v23}

The ML-reliability model \V2 was obtained by fine-tuning \V1 on the Zooniverse `stable' Rubin labels (see \autoref{sec:zooniverse} and \autoref{tab:total_data_zoo_analysis}) and deployed on the initial LSST alerts (February 2026). 

The \V2 model was also tested against the COSMOS injections. Results are shown in \autoref{fig:cosmos_v02}. 
The optimal balance of purity and completeness is achieved at \rel=0.501 (82\% purity and 82\%  completeness). 
\tatianagmh{This CNN, like any other, can be affected by ``catastrophic forgetting'' \citep{mccloskey1989catastrophic}, where a NN forgets previously learned information when trained on new data. \V2, fine-tuned only with the Zooniverse `stable' data, suffered from this behavior, leading to a \rel\ score that was biased against low SNR sources (See \autoref{sec:comparison} and \autoref{fig:cosmos_compare_models}). This motivated the development of \V3.}
Given the currently limited number, reliability, and variety of labeled instances, which are biased toward high-SNR sources (\autoref{sec:bayesian}), the inclusion of injected \DiaSource{}s is an effective mitigation strategy at this stage, as we will show in \autoref{sec:comparison}.

The model \V3 version was fine-tuned on a combination of Zooniverse `stable' Rubin labels (the same data that was used to train \V2) and LSSTComCam injections (the same data that was used to train \V1).  
In testing, the model reached a purity $\geq 95\%$ and completeness $\geq 90\%$ with threshold values $0.808\leq$\rel $\leq0.833$ on the test LSSTCam data without injections. For reference, when tested on the LSSTComCam data with injection, the same performance was achieved for a larger range of thresholds: $0.129 \leq $ \rel $\leq 0.899$. 
\autoref{fig:dp2_performance} shows the corresponding purity and completeness curves. Thus, this training strategy retains performance from the initial training, and the performance on real data is significantly improved compared to \V1.

\begin{figure}
    \centering
\includegraphics[width=1\linewidth]{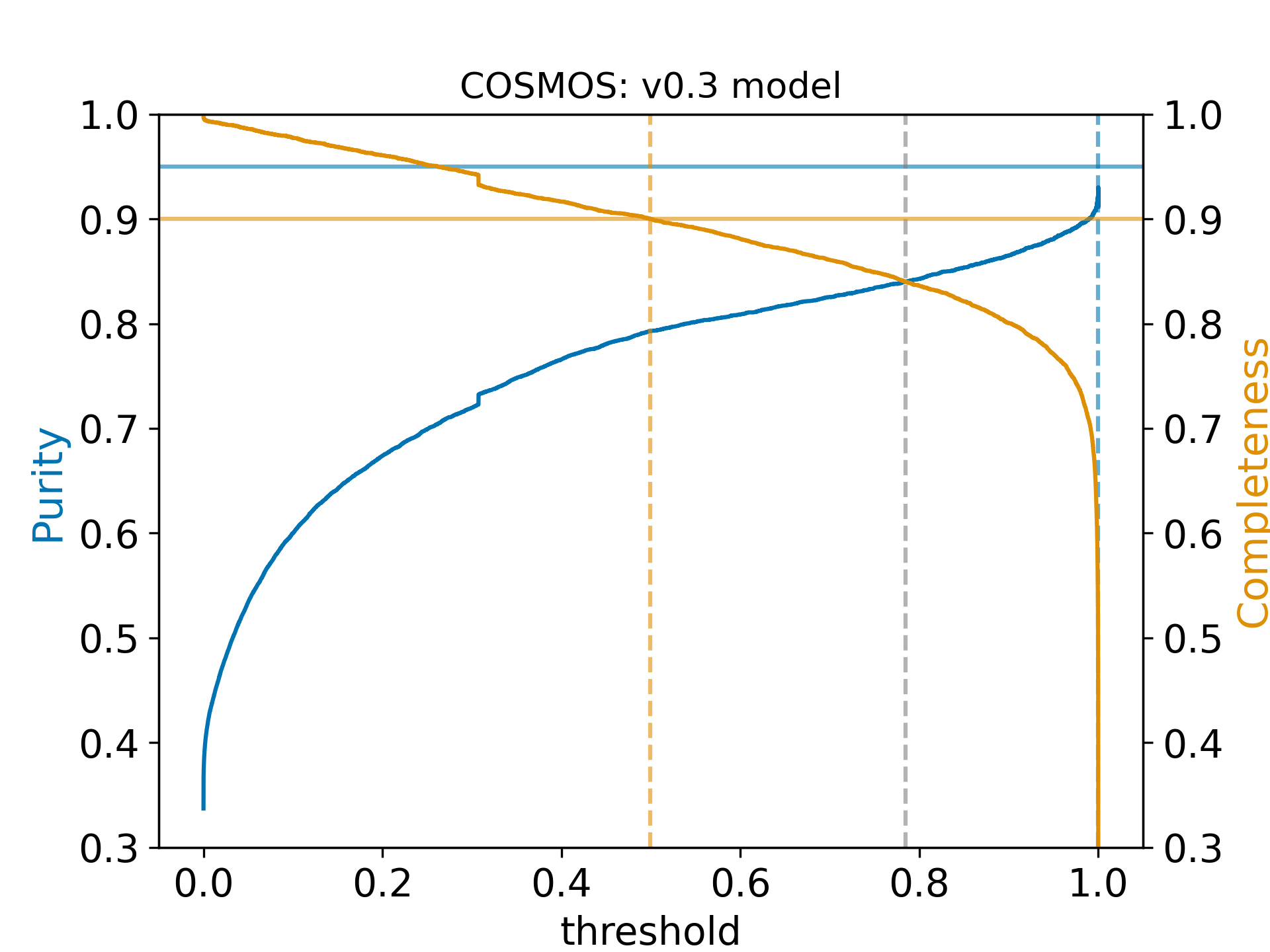}
    \caption{Performance of the \V3 model (purity and completeness curves) on fake sources injected into the COSMOS field LSSTCam images. See  \autoref{fig:cosmos_dp1} for a description of the plot design. \tatianagmh {Minimum completeness and purity are reached at thresholds 0.499 and 1.000. Intersection occurs at 0.785.}}
    \label{fig:cosmos_dp2}
\end{figure}

The \V3 model performance on the COSMOS injection is shown in \autoref{fig:cosmos_dp2}. 84\% Purity and 84\% Completeness are achieved at $\rel=0.785$.

\begin{figure*}[htb!]
    \centering
\includegraphics[width=0.45\linewidth]{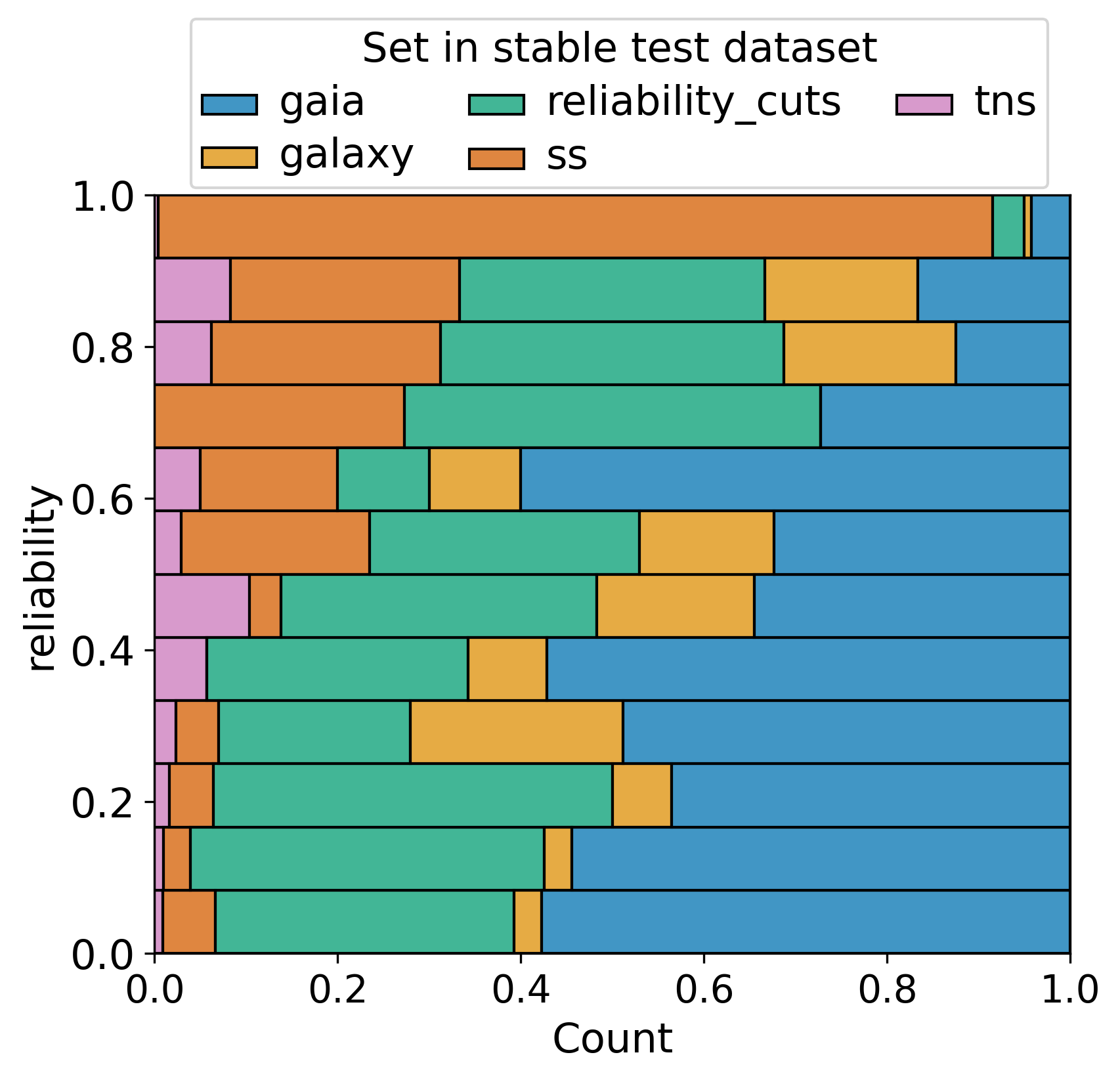}
\includegraphics[width=0.48\linewidth]{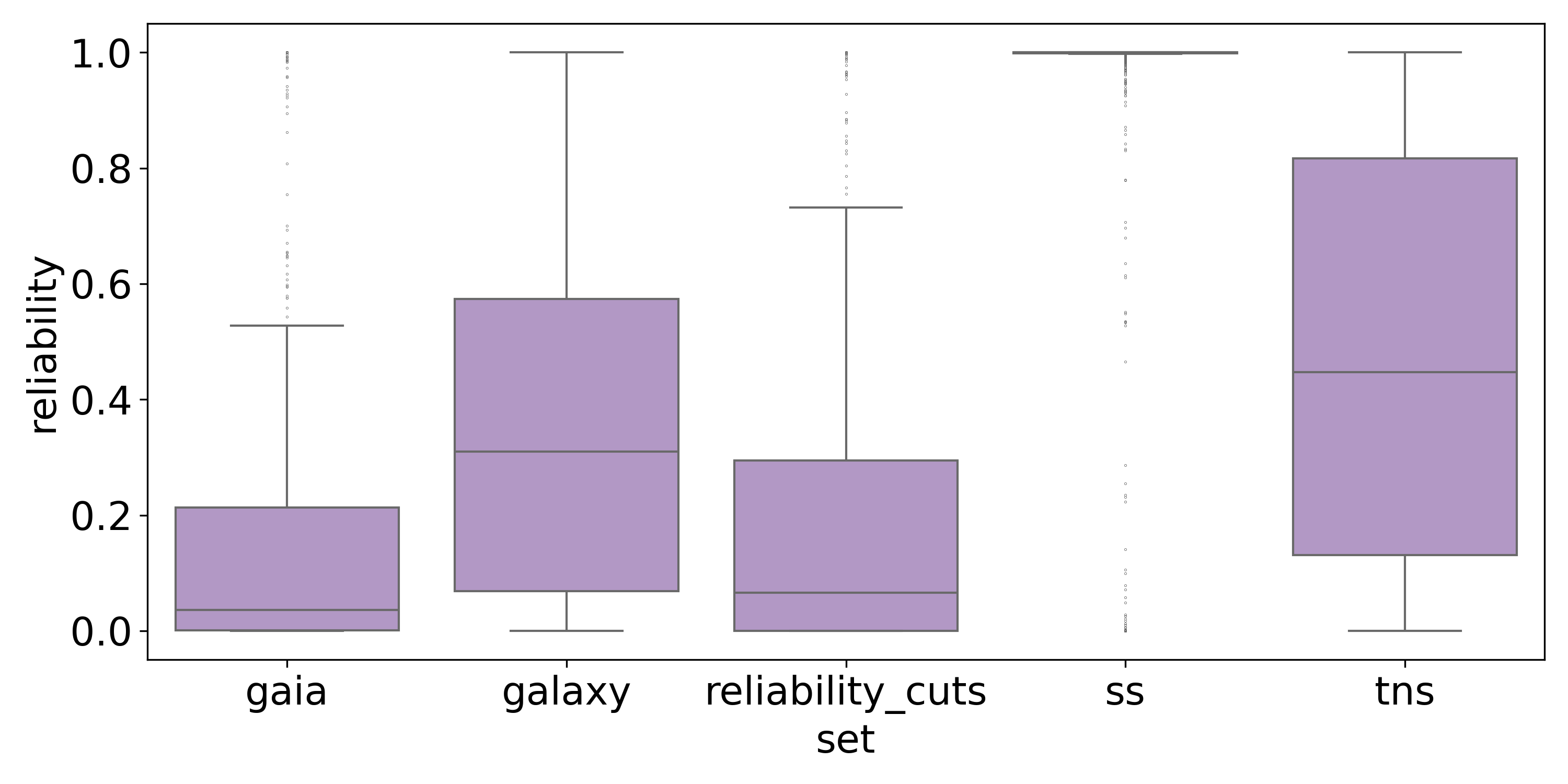}
    \caption{\rel\ with the \V3 ML-reliability model on test data without fake injections. On the left, the fraction of labels by score range. The majority of high scores come from matches with Solar System objects (\texttt{ss}, see \autoref{sec:data}) while all other sets contribute to all score ranges. On the right, while the distribution of Solar System objects is highly compressed near $\rel=1$, the Gaia cross-matches and  high \V1 score LSSTComCam detections have characteristically low scores.}
    \label{fig:distribution_rel_score}
\end{figure*}

The distribution of \V3 \rel\ per data origin is shown in \autoref{fig:distribution_rel_score}. In spite of encouraging overall performance metrics, once again, we see that nearly all Solar System detections receive a $\rel\sim1$ while the \rel\ for other data sources varies, with Gaia and the high-confidence \V1 labels (`reliability\_cuts') receiving generally low \rel.

\begin{figure*}[htb!]
    \centering
    \includegraphics[width=1\linewidth]{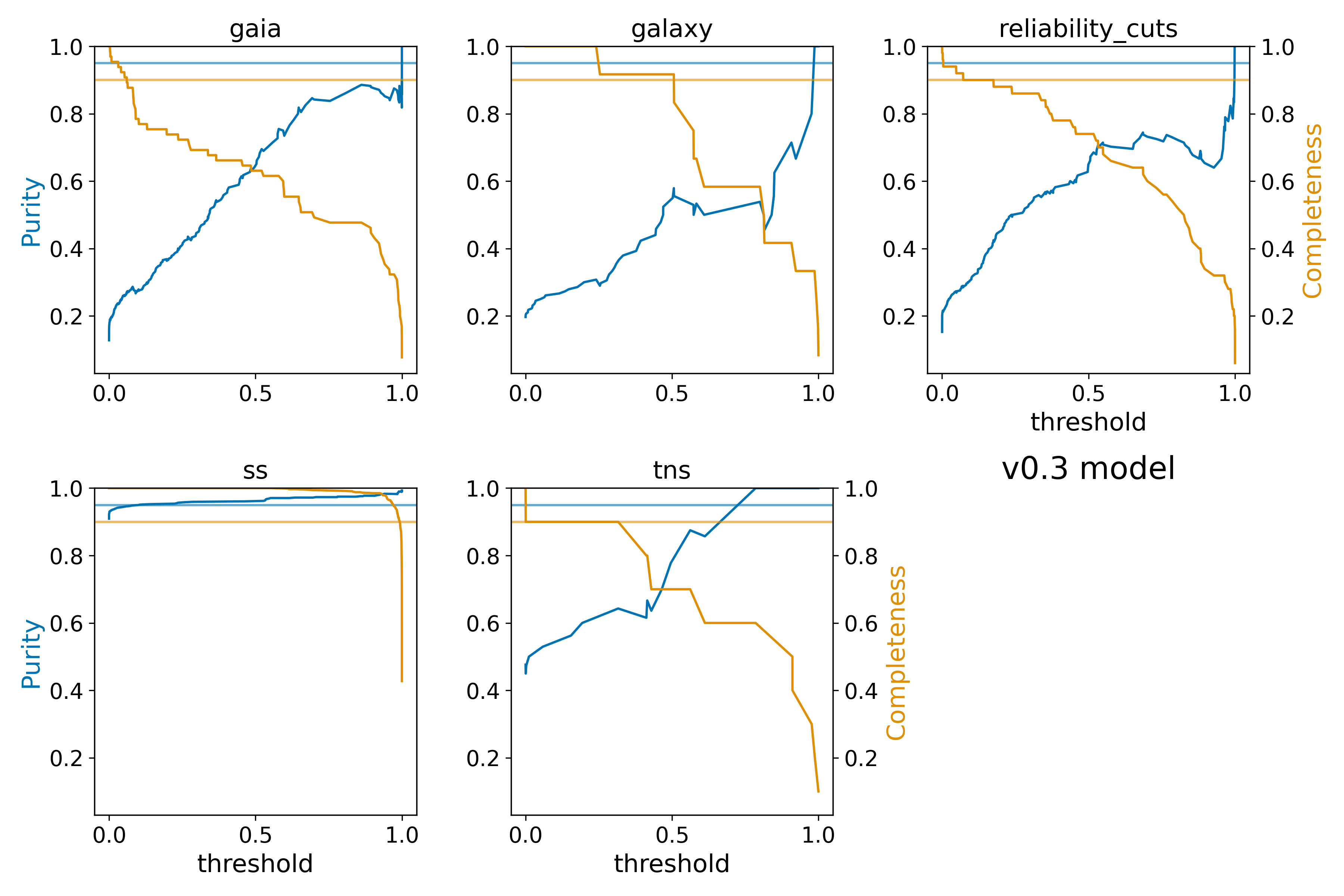}
    \caption{Purity and completeness per data origin for test data without fake injection (Zooniverse labels) for the \V3 model. As in  \autoref{fig:cosmos_dp1}, requirements (\autoref{sec:req-ML-reliability model}) are indicated by horizontal lines.}
    \label{fig:dp2_performance_byset}
\end{figure*}

The full Purity and Completeness curves per data origin as measured on the original test data are shown in \autoref{fig:dp2_performance_byset}.

The \cite{inada2026transformer}  model was trained from scratch on the \diff, \sci, and \tmpl\ images using the whole LSSTComCam dataset, and then was fine-tuned on the same dataset as the \V3 model. On the test LSSTCam data without fake injections, the model reached a purity $\geq 95\%$ and completeness $\geq 90\%$ with threshold values $0.622 \leq $\rel $\leq 0.880$. Purity and completeness intersect at threshold 0.581 with 94.7\%. On the LSSTComCam injection test set, the model reached a purity $\geq 95\%$ and completeness $\geq 90\%$, obtained with values $0.145 \leq $ \rel $\leq 0.975$. Purity and completeness intersect at threshold 0.531 with 98.0\%. Overall, the transformer-based model is $\sim 1\%$ better than the ML-reliability model; the largest difference is for the LSSTCam Zooniverse data, indicating the transformer-based model, which has $1\times{10^3}$ more parameters than the CNN used here, is marginally better at identifying general features of the data. However, this test also demonstrates that the current bottleneck in the Rubin ML-reliability model is not in the architecture, but in the data: we are balancing a relatively small number of confident labels, a large number of labels with noise, and the underlying evolving characteristics of the LSST images.

\subsection{Model thresholds}\label{sec:thresholds}
Figures \ref{fig:cosmos_dp1}-\ref{fig:cosmos_dp2} and \autoref{fig:dp2_performance_byset} 
offer a comprehensive view of the model performance and empower the user to choose the threshold that best suits their scientific interests and requirements on purity and completeness. 
Given the high volume of \DiaSource{}s produced by the AP at the moment of writing, and to mitigate the impact on APDB (Alert Production Database), when generating alerts and identifying detections for downstream analysis (\eg\ forced photometry), a reliability value cutoff is implemented for each model by Rubin. Detections below the \rel\ cut-off are not further analyzed. The cutoff is determined by analyzing the behavior of the model against properties of the \DiaSource{}s, as will be discussed in the next session. This cutoff reduces the amount of \B\ that reaches the Brokers and the scientific community in the early stages of LSST. The current cutoff values are 0.1, 0.5, and 0.5 for the \V1, \V2, and \V3 models, respectively. We expect to lower that threshold for future versions of the ML-reliability model.

\phantomsection
\phantomsection
\phantomsection
\phantomsection
\vspace{4cm}
\subsection{Model versions comparison}\label{sec:comparison}
\begin{figure}[h!]
    \centering
    \includegraphics[width=1\linewidth]{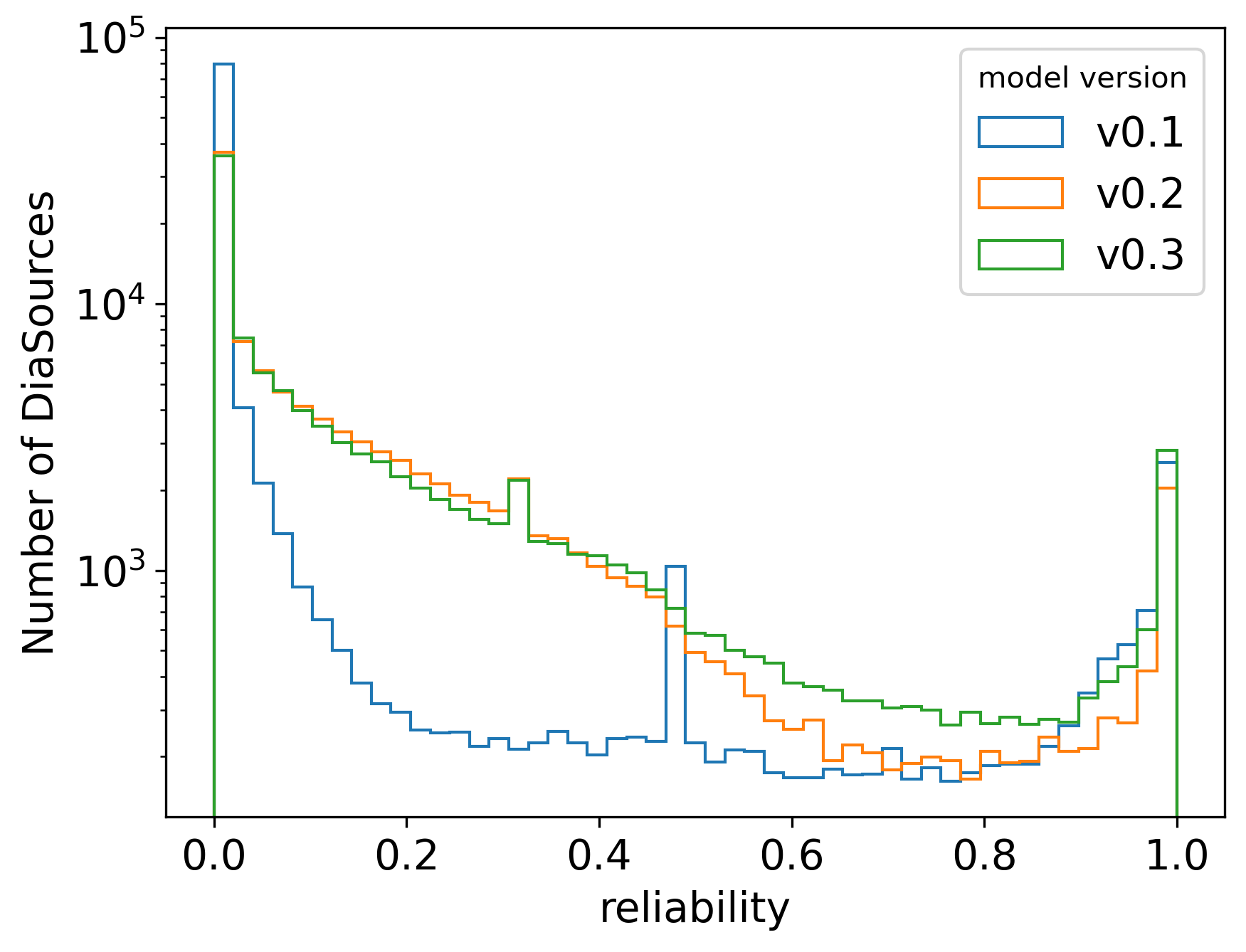}
    \caption{Distribution of the \rel\ score for each model version.}
    \label{fig:distribution_rel_score_versions}
\end{figure}

The distribution of the \rel\ for a random set of LSSTCam \DiaSource{}s is shown in \autoref{fig:distribution_rel_score_versions} for all three model versions. Besides the peaks at $0$ and $1$, which are expected for a binary classifier, each model presents a third peak, at $\rel \sim 0.5$ for the \V1 model, and $\rel \sim 0.3$ for both the \V2 and \V3 models. The peak corresponds to when the \sci\ (and \diff ) image contains some rows or columns full of \texttt{NaN} values. Aside from this trivial feature, the distribution has a minimum close to $\rel=0.8$ and a much gentler rise toward smaller values in \V2 and \V3 than in \V1. This is a manifestation of the overconfidence that was built into model \V1 by training on simulated data:  the uncertainty expressed by \V2 and \V3 reflects a more sophisticated understanding of the complexity and diversity of DIA outcomes (\eg{} the presence of imperfect subtractions and variability may and do occur jointly).

\begin{figure*}[htb!]
    \centering
    \includegraphics[width=0.95\linewidth]{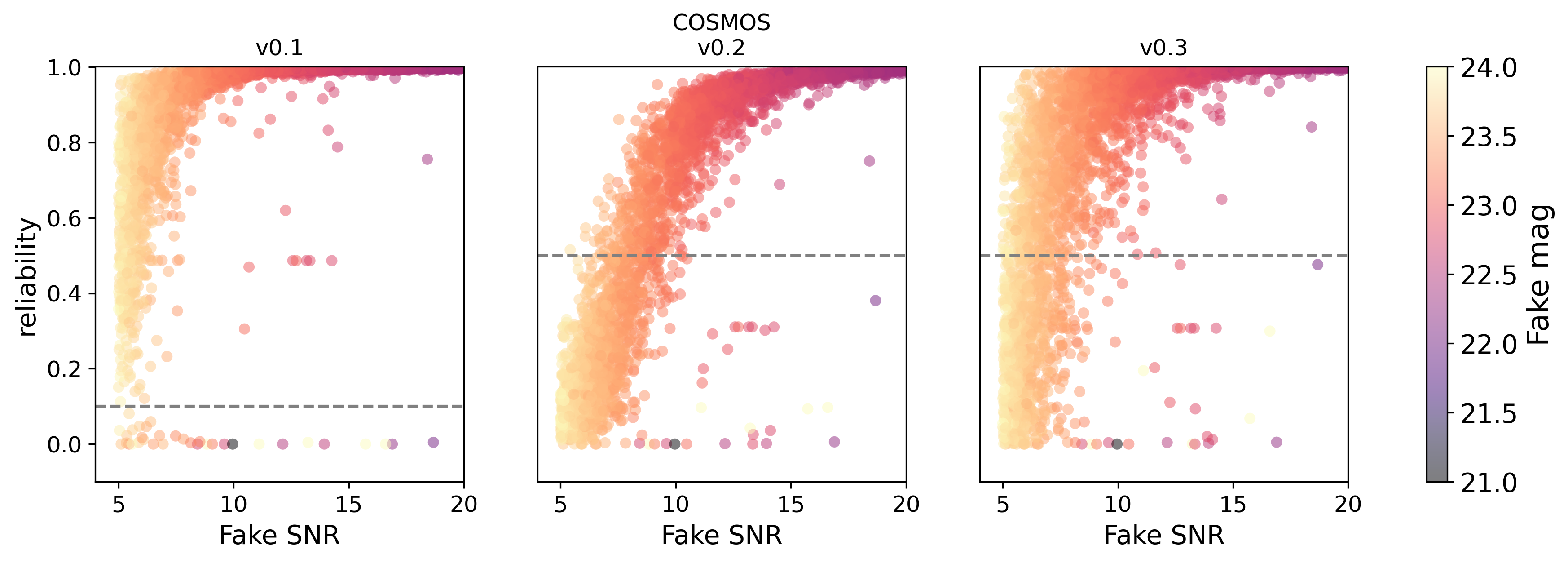}
    \caption{\rel{} score against SNR for each model version for a set of fake \DiaSource{}s in the magnitude range $m=24-21$ from an injection run outside of the training set. The horizontal dashed line indicates the \rel\ cutoff for each model version: 0.1 for \V1 and 0.5 for both \V2 and \V3 (see \autoref{sec:thresholds}). 
    }
    \label{fig:cosmos_compare_models}
\end{figure*}

The behavior of each model against SNR for a fake injection run outside of the training data set is shown in \autoref{fig:cosmos_compare_models}. 
The slope of the distribution of \rel\ for \V2 as a function of SNR in the region $0\leq\text{SNR}\lesssim12$ indicates a model bias which we attribute to a bias in the volunteer's label, as discussed in \autoref{sec:bayesian} (see \autoref{fig:gt_snr_byset}). This bias is mitigated by the inclusion of fakes (injections) in the \V3 model data.

\begin{figure*}[htb!]
    \centering
    \includegraphics[width=0.95\linewidth]{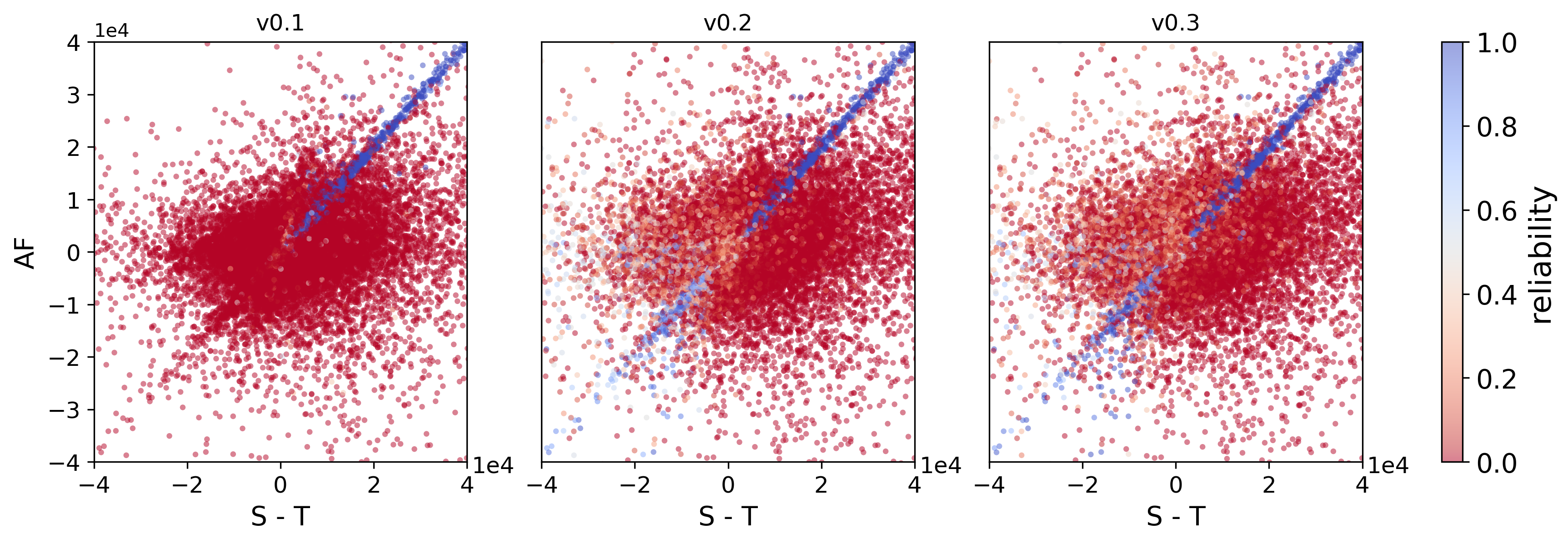}
    \caption{DIA Aperture Flux (AF) {\it vs.} ScienceFlux - TemplateFlux (S-T) colored by the \rel\ for each model version for a random set of \DiaSource{}s.}
    \label{fig:st_apflux}
\end{figure*}
\begin{figure*}[h!]
    \centering
    \includegraphics[width=0.95\linewidth]{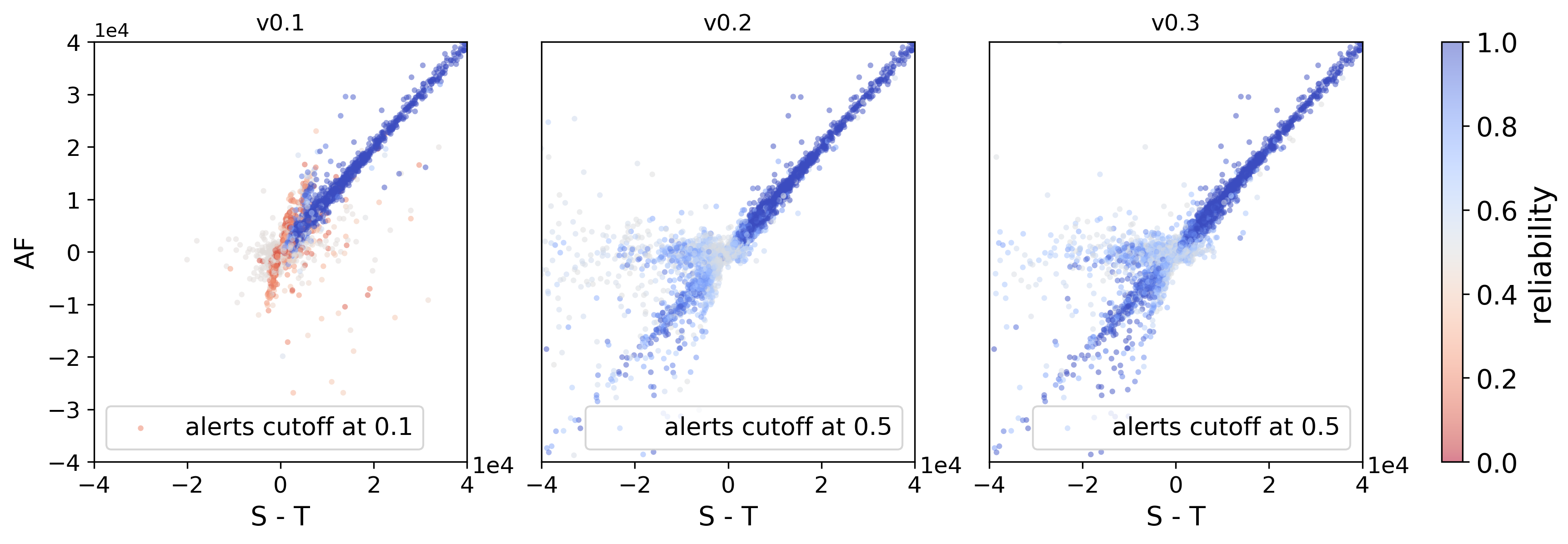}
   \caption{DIA Aperture Flux (AF) {\it vs.} ScienceFlux - TemplateFlux (S-T) colored by the \rel\ with a cutoff for each model version for a random set of \DiaSource{}s.}
    \label{fig:st_apflux_cutoff}
\end{figure*}

\begin{table*}[htb!]
\centering 
   \begin{tabular}{|c|p{15cm}|c|}
    \hline
        \textbf{Feature} & \multicolumn{1}{|p{13cm}|}{\textbf{Description}} & \textbf{Category} \\ \hline
         trailLength &  \multicolumn{1}{|p{13cm}|}{Maximum likelihood fit of trail length} & Morphology \\ \hline
         extendedness &\multicolumn{1}{|p{13cm}|}{A measure of extendedness, computed by comparing an object's moment-based traced radius to the PSF moments. extendedness = 1 implies a high degree of confidence that the source is extended. extendedness = 0 implies a high degree of confidence that the source is point-like} & Morphology \\ \hline
         bboxSize & \multicolumn{1}{|p{13cm}|}{Size of the square bounding box that fully contains the detection footprint} & Morphology \\ \hline
         ixx &\multicolumn{1}{|p{13cm}|}{Adaptive second moment of the source intensity}&Morphology \\ \hline
         iyy &\multicolumn{1}{|p{13cm}|}{Adaptive second moment of the source intensity}&Morphology \\ \hline
        snr &\multicolumn{1}{|p{13cm}|}{The signal-to-noise ratio at which this source was detected in the difference image}&Photometry \\ \hline
        psfFlux &\multicolumn{1}{|p{13cm}|}{Flux for Point Source model. Note this actually measures the flux difference between the template and the visit image}&Photometry \\ \hline
        scienceFlux &\multicolumn{1}{|p{13cm}|}{Forced photometry flux for a point source model measured on the visit image centered at \DiaSource{} position}&Photometry \\ \hline
        templateFlux &\multicolumn{1}{|p{13cm}|}{Forced photometry flux for a point source model measured on the template image centered at the DiaObject position}&Photometry \\ \hline
        apFlux &\multicolumn{1}{|p{13cm}|}{Flux in a12-pixell radius aperture on the difference image}&Photometry \\ \hline
        raErr &\multicolumn{1}{|p{13cm}|}{Angular error of Right Ascension ($\delta$RAcos(Dec))}&Astrom \\ \hline
        decErr &\multicolumn{1}{|p{13cm}|}{Angular error of dec}&Astrom \\ \hline
        ra\_dec\_Cov &\multicolumn{1}{|p{13cm}|}{Covariance between Right Ascension (RAcos(Dec)) and dec}&Astrom \\ \hline
        psfFluxErr &\multicolumn{1}{|p{13cm}|}{Uncertainty of psfFlux}&Errors \\ \hline
        scienceFluxErr &\multicolumn{1}{|p{13cm}|}{Estimated uncertainty of scienceFlux}&Errors \\ \hline
        templateFluxErr &\multicolumn{1}{|p{13cm}|}{Uncertainty of templateFlux}&Errors \\ \hline
        apFluxErr &\multicolumn{1}{|p{13cm}|}{Estimated uncertainty of apFlux}&Errors \\ \hline
        psfChi2 &\multicolumn{1}{|p{13cm}|}{Chi\textsuperscript{2} statistic of the point source model fit}&Errors \\ \hline
        psfFlux/psfFluxErr* & \multicolumn{1}{|p{13cm}|}{psfFlux/psfFluxErr} & Errors \\\hline
        S-T-AF* &\multicolumn{1}{|p{13cm}|}{(scienceFlux-templateFlux)/apFlux}&Errors \\ \hline
       
    \end{tabular}
    \caption{\DiaSource{} catalog features used for the interpretability analysis of the \rel\ and the CNN model latent representations. The descriptions were extracted from the \texttt{DiaSource} catalog\footref{fn:diaschema}. Quantities indicated by * are derived from, but not directly available in, the \texttt{DiaSource} catalog.}
    \label{tab:dia_features_inter}
\end{table*}

Following the basic idea behind the DIA, where the flux of the \DiaSource{} in the \diff\ image is expected to be the subtraction of the \sci\ flux from the \tmpl\ flux, we show the flux measured by aperture photometry on the \diff\ image (AF) against the difference in flux measured in the \sci\ and \tmpl\ images (S-T) in \autoref{fig:st_apflux}, and the corresponding \rel. In an ideal case, these two values should follow a 1-1 relation (linear relation), and we would expect to have high reliability scores for \DiaSource{}s that fall on or near the diagonal in \autoref{fig:st_apflux}. Deviation from that diagonal may indicate some deviation from the basic flux measurement, and therefore a potential \B\ object, which should produce a low \rel{} score. \autoref{fig:st_apflux_cutoff} shows the same data but with the current \rel{} cutoffs applied ($\rel=0.1$ for \V1, $\rel=0.5$ for \V2 and \V3). Generally, we see a strong and encouraging dependence of \rel\ on the ratio of DIA and \sci-\tmpl\ flux, with deviation mostly near (AF, S-T) = (0,0), where low SNR sources tend to get low \rel , as seen before. We also see an excess of $\rel>0.5$ for \V2 and \V3 throughout the lower-left quadrant of the plot (AF$<$0 and S-T$<$0), \ie{} negative flux sources, while these sources receive extremely low scores in \V1 because this model was not trained on negative flux detections. We note that negative sources are likely to be uncharacteristically common in the current DP1 and DP2 DIA due to the proximity in time of the \tmpl\ generation with the \sci\ image collection, and to the short timeline during which the templates were constructed, which increases the probability that the templates include flux from transient sources in their declining phase (for most transients, the rising time is much shorter than the fading time). \tatianagmh{Variable objects such as Active Galactic Nuclei (AGN) and eclipsing binaries can also be detected as negative sources on the \diff\ images.}

\begin{figure*}[htb!]
    \centering
    \includegraphics[width=0.95\linewidth]{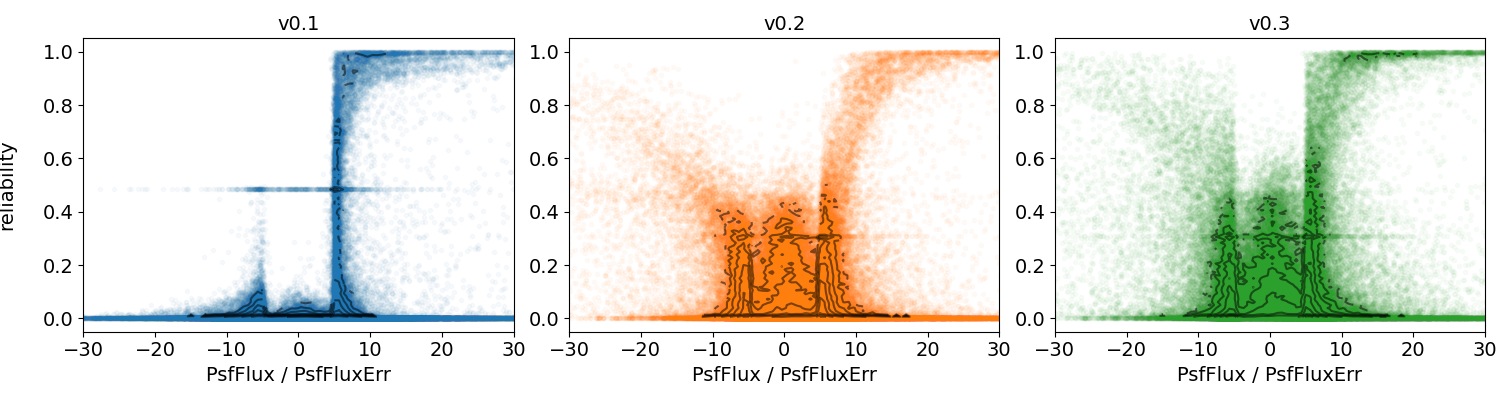}
    
    \caption{\rel\ {\it vs.} \texttt{psfFlux/psfFluxErr} for each model version for a random set of \DiaSource{}s.}
    \label{fig:psf/psferr_rel}
\end{figure*}

\begin{figure*}[t!]
    \centering
    \includegraphics[height=14cm]{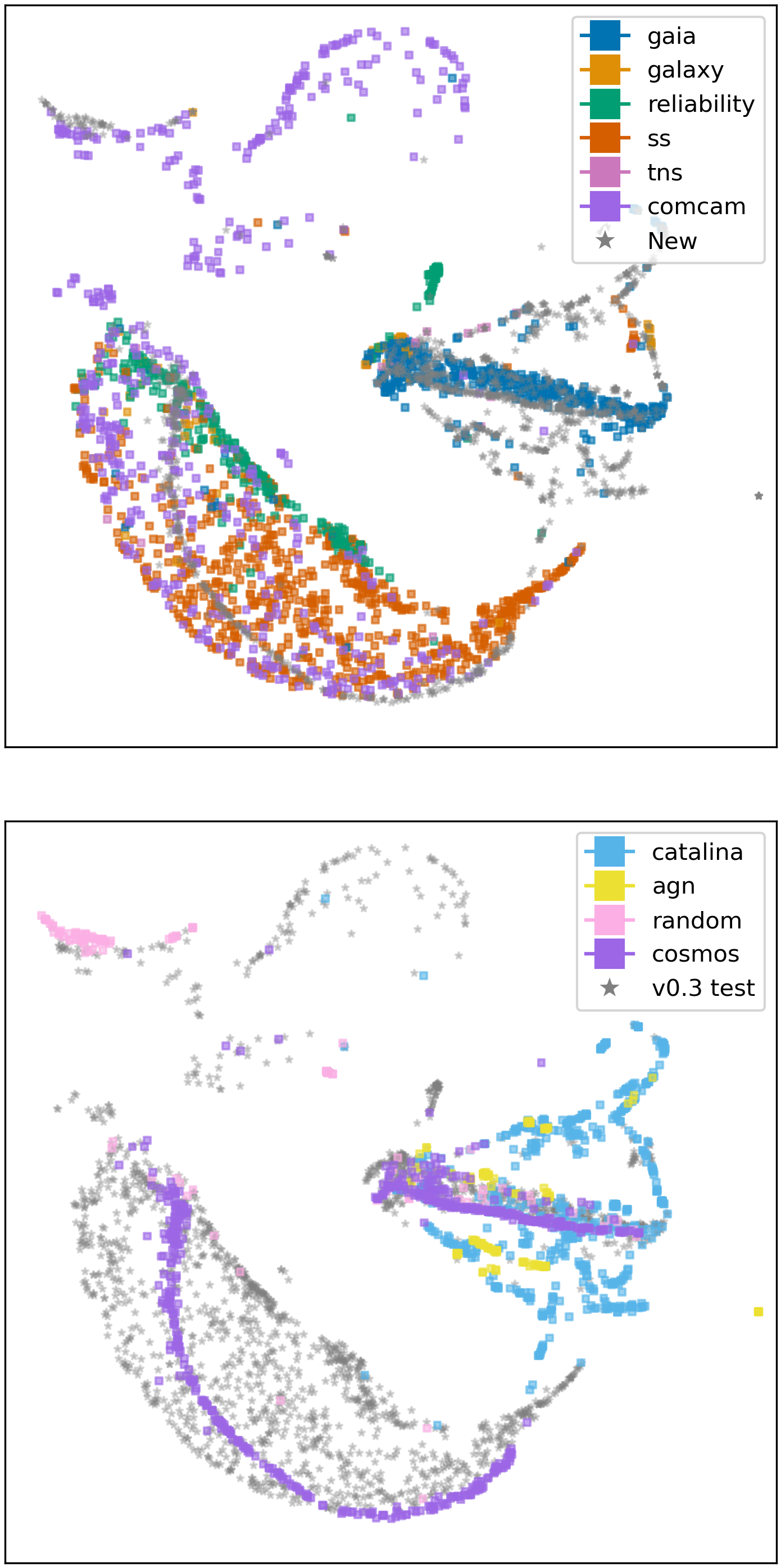}
    \includegraphics[height=14cm]{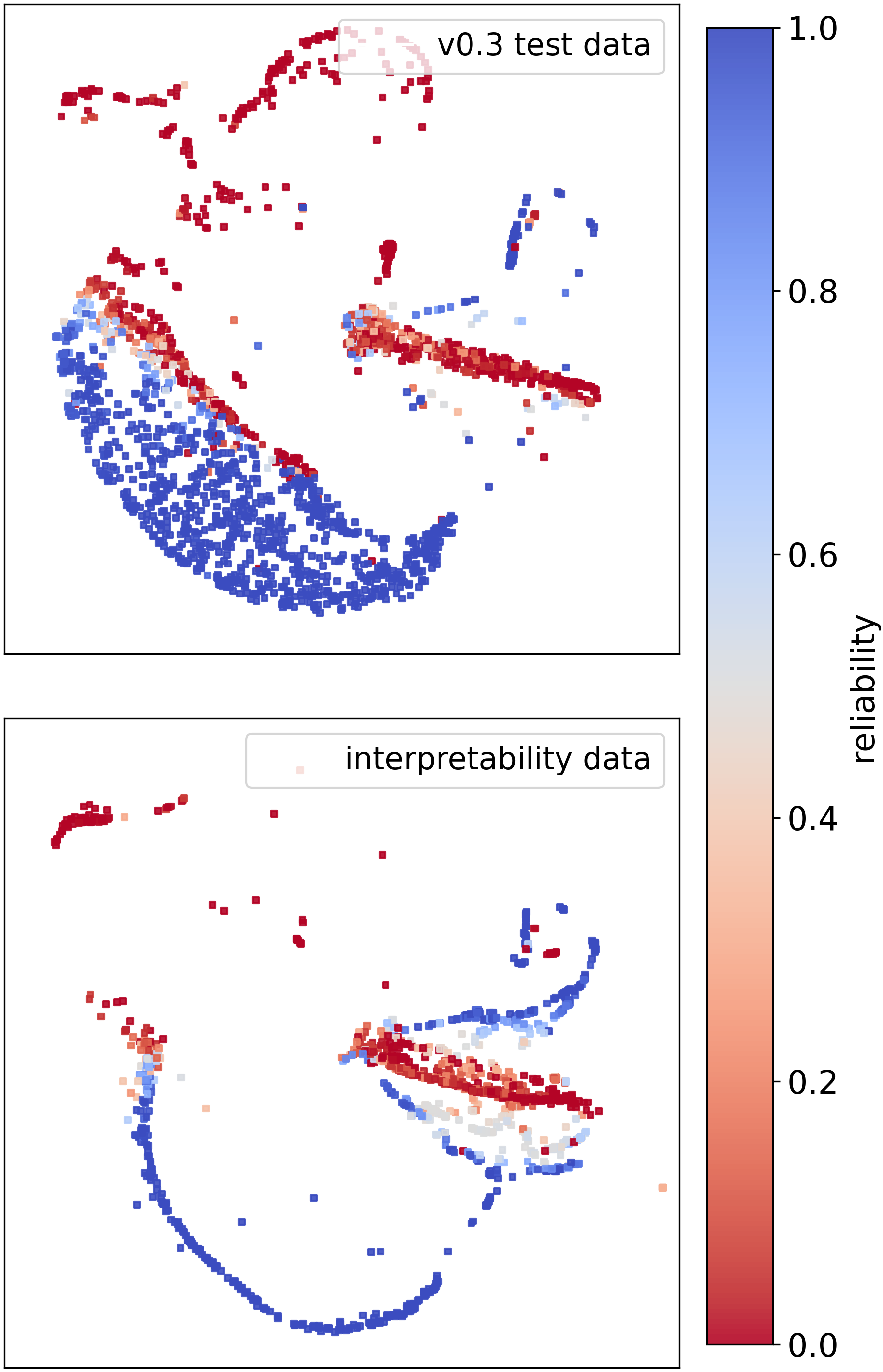}
    \caption{The flattened layer of the ML-reliability model with 256 neurons (see \autoref{fig:cnn_arch}) is extracted to then apply UMAP and obtain a 2-dimensional reduced projection. \emph{Left} The 2D map is color-coded by each source type; both the \V3 training data and the new-post-release data are shown in each panel, but in the top panel the old data is highlighted in color, and in the bottom panel the new-post-release data is. \emph{Right} Same as \autoref{fig:umap_class_all} but color-coded by \rel\ from the \V3 model. Only \V3 data (new-post-release) is shown in the top (bottom) panel.}
    \label{fig:umap_class_all}
\end{figure*}

The ratio of the quantity \texttt{psfFlux} (Flux for Point Source model) and the respective error (\texttt{psfFluxErr}) against \rel{} is shown, for each model, in \autoref{fig:psf/psferr_rel}. 
For the \V1 model, where \DiaSource{}s with negative flux were not included in the training set, which is composed entirely of injections, the model assigned to all \DiaSource{}s with negative flux values a reliability score  $\rel<0.5$. The \rel\ in \V2 and \V3 shows a more complex functional dependence on the ratio of \texttt{psfFlux} to its error; sources in the region $-5\lesssim\texttt{psfFlux}/\texttt{psfFluxErr}\lesssim5$ are unlikely to get $\rel>0.6$. This is likely in part a reflection of the bias against low SNR sources already discussed in this section (\autoref{fig:distribution_rel_score_versions}); \V3, however, shows sharper edges separating the $|\texttt{psfFlux}/\texttt{psfFluxErr}|<0.5$ region, indicating values up to $|\texttt{psfFlux}/\texttt{psfFluxErr}|<0.5$ can achieve high \rel . Sources with values outside of this region can result in any value of \rel, although in \V2, sources with $\texttt{psfFlux}/\texttt{psfFluxErr} \lesssim -5$ were less likely to result in high \rel\ with a visible near-linear correlation of \rel{} with $|\texttt{psfFlux}/\texttt{psfFluxErr}|$. This effect is again likely related to the diminished dependence of \rel\ on SNR in \V3 compared to \V2, as described above.
\section{Interpretability \V3 model}\label{sec:interpretability}

To interpret the decisions of the \V3 model, we explored two latent-space representations of the data: the flattened last convolutional layer (256 neurons) and the first linear layer (32 neurons, \texttt{fc1} in \autoref{fig:cnn_arch}). We compared the model's prediction (\rel ) with 18 features from the \DiaSource{} catalog,\footnote{See  \url{https://sdm-schemas.lsst.io/ppdb.html\#DiaSource} for the features schema. \label{fn:diaschema}} and two features derived from the catalog values:  \texttt{psfFlux/psfFluxErr}, which we already discussed (see \autoref{fig:psf/psferr_rel}) and \texttt{S-T-AF}, the DIA-flux residual ratio obtained by subtracting the flux measured in the \sci\ image from the one measured at the \tmpl\ image, over the one measured at the \diff\ image. These features measure distinct source properties and were grouped into four categories—morphological, photometric, astrometric, and error-related—as detailed in \autoref{tab:dia_features_inter}. This comparison allows us to assess whether the \V3 model's internal representations encode physically interpretable information.

The data used for this interpretability analysis is described in \autoref{sec:data-additional}; we refer to it as ``new-post-release data''. We also show results on the test data from the \V3 training process.

For the 256-neuron layer, we performed a qualitative analysis by projecting the layer's output into two dimensions using the Uniform Manifold Approximation and Projection (UMAP, \citealt{mcinnes2018umap},  \autoref{sec:interpretability-umap}), which preserves both local and global structure. For the 32-neuron layer, we performed a quantitative analysis using Mutual Information (MI, \citealt{shannon1948mathematical}, \autoref{sec:MI}), which captures nonlinear dependencies. 

\subsection{UMAP projection and the last convolution layer}\label{sec:interpretability-umap}
We projected the 256-neuron activations into two dimensions using UMAP. UMAP \citep{mcinnes2018umap} is a non-linear manifold learning–based dimensionality reduction method that is fitted (trained) on a dataset to learn a low-dimensional embedding by optimizing a fuzzy topological representation of the data's local neighborhood structure. To train UMAP, we used two training data sets, the new-post-release data and a subset of the data used to train \V3, and we applied the learned transformation to the corresponding test subsets.

\begin{figure*}
    \centering
    \includegraphics[width=1\linewidth]{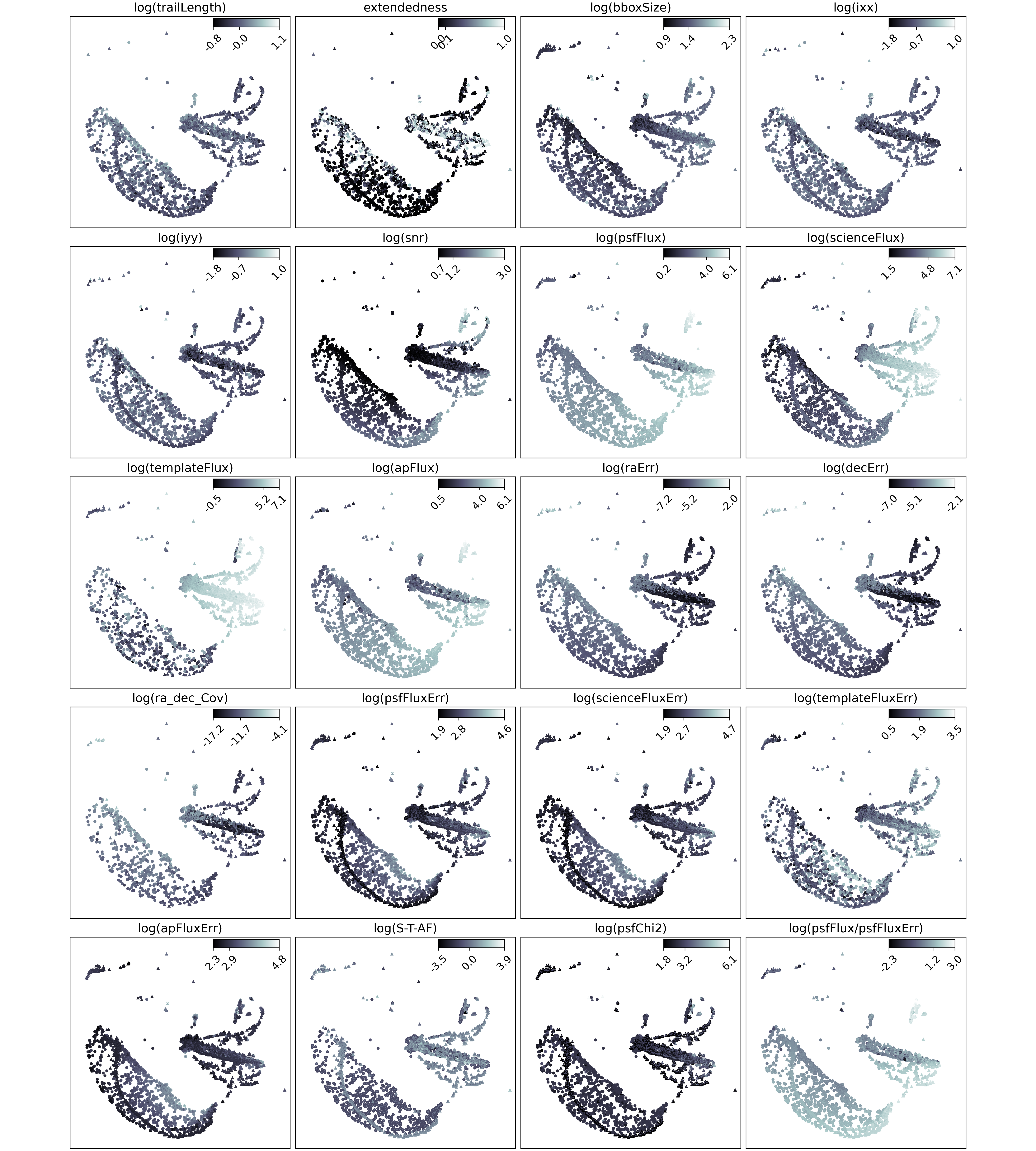}
    \caption{The flattened layer with 256 neurons is extracted to then apply UMAP to obtain a 2-dimensional reduced space. The 2D map is color-coded with \DiaSource{} catalog features. The point markers show the test data used to validate the \V3 model, and triangle markers indicate new data that was collected after the \V3 model was released.}
    \label{fig:umap}
\end{figure*}

\autoref{fig:umap_class_all} shows the UMAP projections color-coded by the source type and by \rel{} (from model \V3). In the left panel of \autoref{fig:umap_class_all}, where both old and new datasets are shown in each panel alternatively as background (gray points) at the top and bottom, we see that the new-post-release data largely overlaps with the \V3 test set. This suggests that \V3 generalizes to new observations. However, the new-post-release data has distinct characteristics: it is more dominant in the cluster on the center-right and much more concentrated in a line in the bottom cluster (this cluster is composed of the COSMOS injections). It densely populates the cluster in the top-left corner, but the top center region has now essentially disappeared --- this cluster was populated by LSSTComCam data in the \V3 dataset, showing that the properties of the system are encoded in this CNN layer, in addition to the properties of the source. This indicated that the new dataset introduces novel patterns not seen during training. This consideration reflects the development of the ML-learning reliability model while the Rubin system is still rapidly evolving; see \autoref{sec:data}. COSMOS injections form a distinct narrow structure, but overlap with the rest of the data at the bottom-center (right cluster), suggesting that the model separates simulated fakes from real sources.
In the right panel, however, we see that the bottom COSMOS distribution is solidly scoring $\rel\sim1$ while the group overlapping the right cluster is likely to be classified $\rel<0.5$.

In \autoref{fig:umap}  we show the resulting projections, with each of the 20 subplots color-coded by a different \DiaSource{} feature (new-post-release data as triangles). Qualitatively, from \autoref{fig:umap}, the UMAP projections reveal structured variation for most features. Flux-related features, however, show the clearest separation: \texttt{scienceFlux} and \texttt{templateFlux} show a left-to-right distribution, partially explained by the same distribution in \texttt{snr}. \texttt{psfFlux} shows a diagonal distribution: high-flux sources cluster in the bottom-center-right region. The different orientation of this distribution shows the encoding of information from the \diff{} image. This suggests that \V3's 256-neuron layer strongly encodes photometric information. In contrast, morphological features (top row) show no apparent clustering or strong gradients, implying that the model may not strongly encode shape information, or that morphological information is not trivially captured in this layer (although later latent layers may still encode it by combining these neurons).

\begin{figure}
    \centering
    \includegraphics[width=1\linewidth]{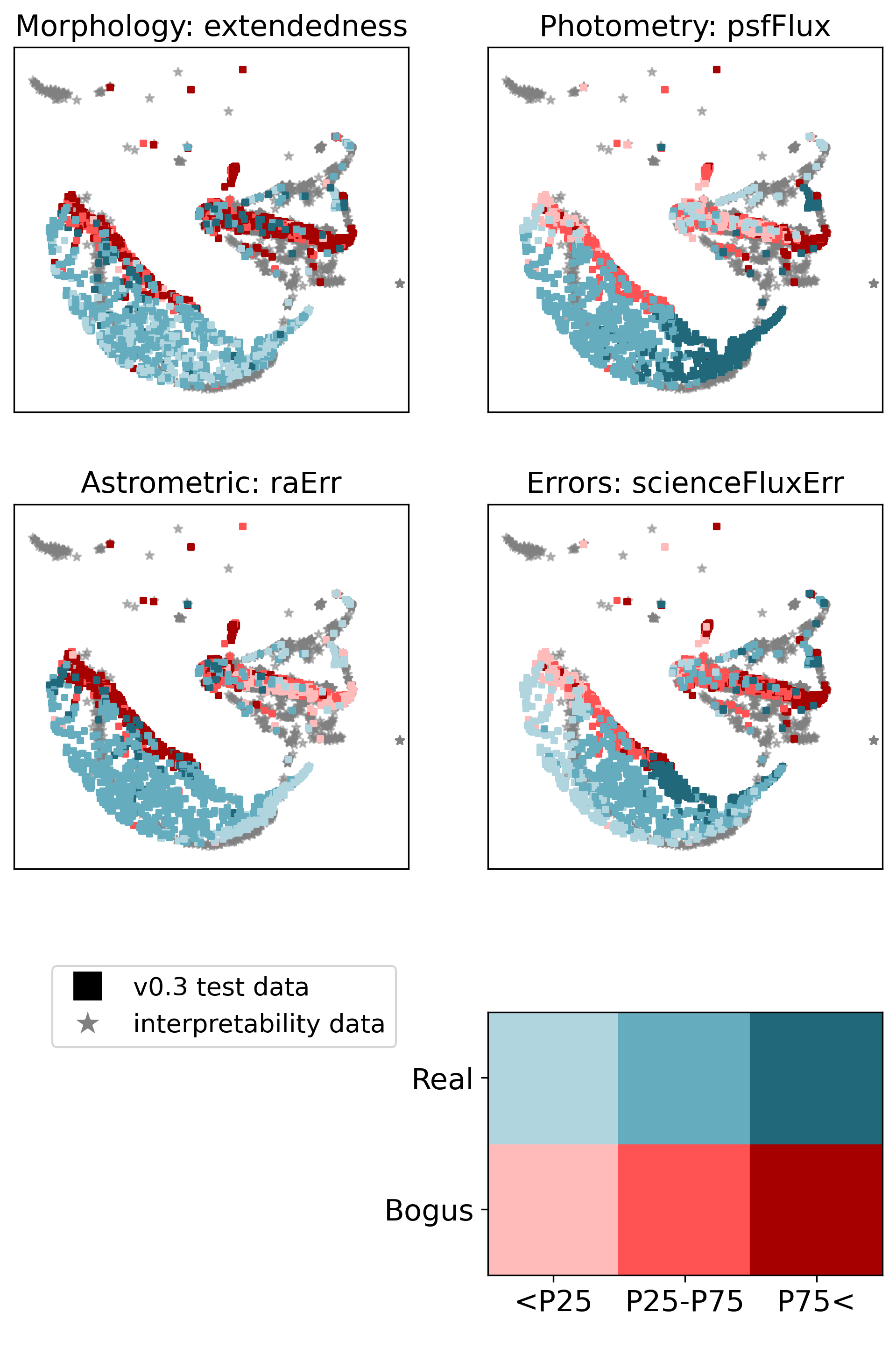}
    \caption{Same 2D representation as in \autoref{fig:umap}, but it is color-coded following a bivariate color scheme, for a subset of \DiaSource{} features, one for each category (morphology: \texttt{extendedness}; photometry: \texttt{psfFlux}; astrometry: \texttt{raErr}; errors: \texttt{scienceFluxErr}). The color square markers show the test data used to validate the \V3 model, and the gray star markers indicate new data that was collected after the \V3 model was released (new-post-release data). Blue and red shades indicate ground-truth \R{} and \B{} nature of the data, respectively. The different saturation levels in color indicate whether the respective feature value falls within one of the three different thresholds: low: $<$25th, mid: 25th–75th, high: $>$75th.  \autoref{app:UMAP} includes figures showing bivariate maps for all features.}
    \label{fig:umap_bi_indataex}
\end{figure}

To further examine the separation of \R{} and \B{} sources, we overlaid ground-truth labels on the UMAP projections, with shading indicating \DiaSource{} feature percentiles (low: $<$25th, mid: 25th–75th, high: $>$75th). One example per feature category is shown in \autoref{fig:umap_bi_indataex} (plots for all features are included in \autoref{app:UMAP}). 
Real sources cluster predominantly on the bottom and left side of the UMAP space, while \B{} sources concentrate on the right, indicating that the model's 256-neuron layer distinguishes real astrophysical transients from artifacts.\footnote{We note, however, that the majority of the bottom cluster is composed of COSMOS injections, largely classified as \R .} Once again, we see the strongest gradients in the flux-related features (\texttt{psfFlux} and \texttt{scienceFluxErr}). Within the largest group, higher difference-image flux concentrates in the narrower (rightmost) region, and lower measurement errors populate the bottom edge. These patterns support that \V3's internal representations capture physically meaningful signal-to-noise and flux information. 

\subsection{Mutual Information and the 1st linear layer}\label{sec:MI}

Mutual Information (MI) is a measure of the relationship between two random variables \citep[$\mathcal{X} $ and $\mathcal{Y}$,][]{piras2023robust}. For discrete variables, MI is defined as:
\begin{equation}
    I(X,Y) = \sum_{y\in\mathcal{Y}}\sum_{x\in\mathcal{X}}p_{(X,Y)}(x,y)\ln\left(\frac{p_{(X,Y)}(x,y)}{p_{X}(x)p_{Y}(y)}\right),
\end{equation}
where 
$p_{(X,Y)}(x,y)$ is the joint probability and $p_{X}(x)$ and $p_{Y}(y)$ are the marginal distributions. MI can be used to investigate the causal connection between deep learning predictions and physical properties (\eg{} in astrophysics, see \citealt{zhang2025interpreting, sedaghat2021machines}). Technically speaking, the MI quantifies how much uncertainty in a variable is accounted for by another variable.


To calculate MI, we need to construct the probability distribution for each variable, and we note that, as shown in \cite{sedaghat2021machines}, the number of bins used to create the distribution changes the outcome. We calculate MI using \texttt{Python Scikit-Learn} \citep{pedregosa2011scikit} 
\texttt{mutual\_info\_regression}.

We explore the statistical dependence between the \rel\ obtained with the \V3 model and features from the \DiaSource{} catalog, computing MI in two settings: (1) between the \DiaSource{} features (see \autoref{tab:dia_features_inter}) and the \rel{} output of \V3, and (2) between the 32-neuron model layer activations and both \rel{} and \DiaSource{} features. \tatianagmh{The MI values discussed in the following sections represent averages over the whole dataset; the interpretation provided here might not be representative of distinct and limited-in-size groups of \texttt{DiaSources} on the data, such as cosmic rays, dipoles, streaks, etc.}

\subsubsection{MI between DIA features and \rel}
\begin{figure}
    \centering
    \includegraphics[width=1\linewidth]{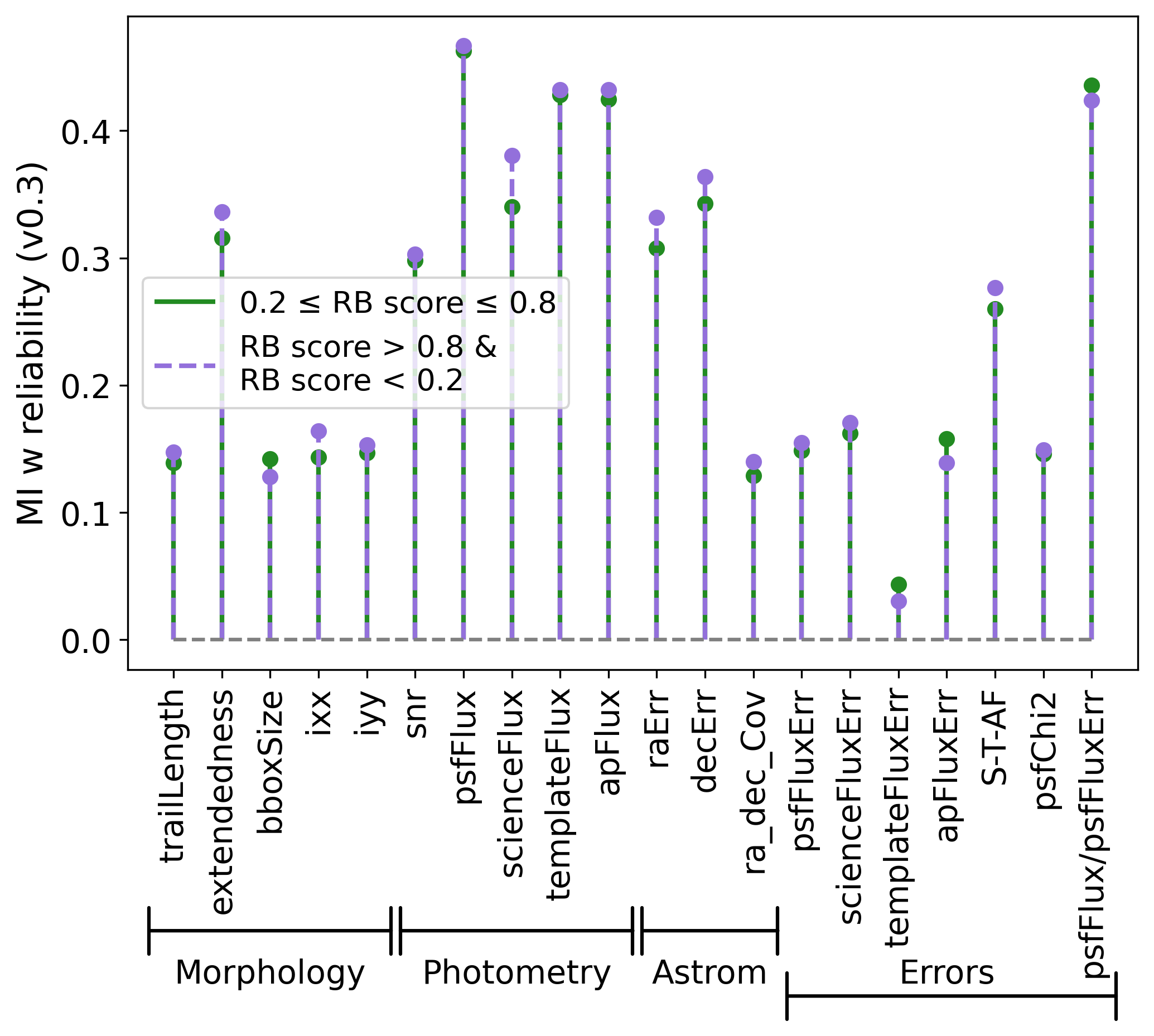}
    \caption{Mutual Information (MI) between the \rel{} from the \V3 model and \DiaSource{} catalog features for the test data used to validate the \V3 model. The 20 features are divided into 5 groups: morphological, photometric, astrometric, and error features. MI is calculated independently for objects whose score is $0.2 \leq \rel \leq 0.8$ in green, and for objects with either $\rel> 0.8$ or $\rel < 0.2$ in purple. } 
    \label{fig:corr_pred_features}
\end{figure}

In \autoref{fig:corr_pred_features} we show MI for two distinct groups. The first one, in green, is sources where there is low confidence in the score, $0.2 \leq \rel \leq 0.8$. The second one, in purple, is where there is high confidence, $\rel<0.2$ and $\rel>0.8$.  We chose these thresholds to isolate ambiguous \emph{vs.} unambiguous predictions. However, we find no significant difference between these two groups: the \rel\ dependence on physical features remains the same whether the prediction is a confident one or not. This suggests that \V3's reliance on physical features is stable across its decision boundary; the model does not switch to qualitatively different information sources when it is uncertain.

On average, the \rel\ shows the strongest dependence on the photometric features, and the weakest on the morphological features. This indicates, complementing the conclusions drawn from the UMAP projection, that the model primarily relies on photometric features rather than shape or spatial structure. However, the MI values are moderate-low ($<0.5$) for all features, indicating that each feature can only partially account for the uncertainty in \rel. 

\begin{figure}
    \centering
    \includegraphics[width=1\linewidth]{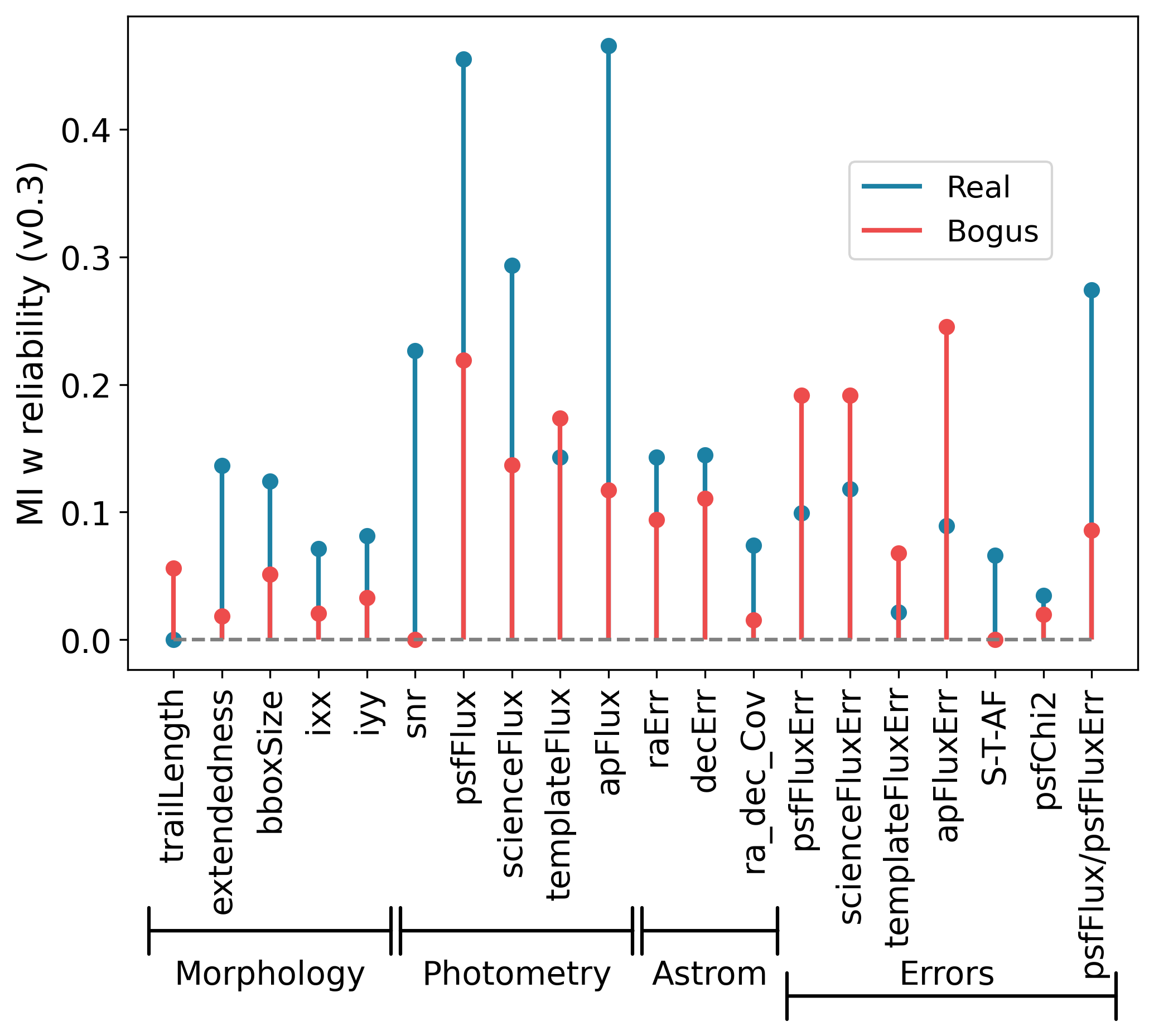}
    \caption{As \autoref{fig:corr_pred_features} but with MI calculated independently for objects whose ground truth is \R{} (blue) and \B{} (red).}
    \label{fig:corr_by_label_pred_features}
\end{figure}

In \autoref{fig:corr_by_label_pred_features}, we show MI independently for ground-truth \R{} (blue) and \B{} (red) sources. MI values are moderate-to-low for all features, as in the previous case; individual features can not fully capture all the information needed to predict the \rel.  Yet, the \rel\ dependence on the majority of the features is higher for \R{} sources.  This suggests that \V3's \rel\ is more tightly coupled to physical source properties for true astrophysical sources; on the other hand, \B{} sources exhibit weaker dependence on catalog features, consistent with the fact that their phenomenological characteristics are diverse, as their origin can be due to a variety of non-systematic subtraction errors or instrumental effects that do not generate a unique pattern.
The difference is more notable for the photometric features. 
Particularly, we note the large MI difference between \R{} and \B{} for \texttt{snr}: the SNR of a source can be any value to classify it as \B , but it is restricted to higher values for a \R{} classification (see \autoref{sec:comparison}).
The large difference between the \R{} and \B{} MI with \texttt{S-T-AF} reflects what was observed in \autoref{fig:st_apflux} and \autoref{fig:st_apflux_cutoff}. \R{} objects tend to produce a cleaner subtraction, and they satisfy the simple idea behind DIA, where the difference between science and template flux shows a linear relationship with the difference flux.

\begin{figure}
    \centering
    \includegraphics[width=1\linewidth]{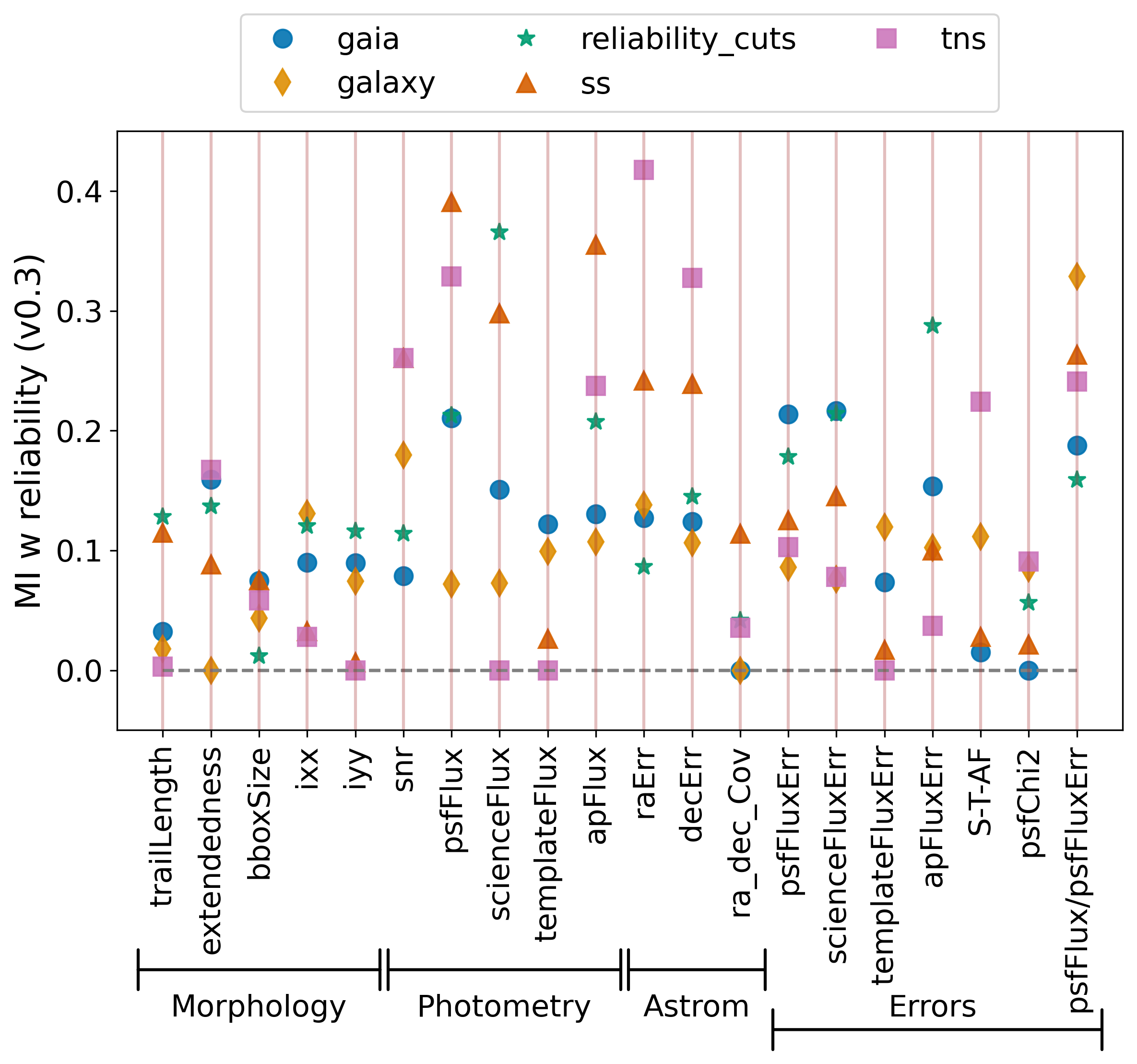}
    \caption{As \autoref{fig:corr_pred_features} but with MI calculated independently for each of the different data types present in the \V3 test data set (see \autoref{tab:list_data}).}
    \label{fig:corr_by_set_zoo_pred_features}
\end{figure}

In \autoref{fig:corr_by_set_zoo_pred_features}, we show MI independently for each unique data type, as in \autoref{tab:list_data}. MI values are all moderate-to-low, following the same trend as the previous plots, confirming that none of the features can, by themselves, fully account for the uncertainty in \rel. On average, for the \texttt{ss} objects,  the dependence between the \rel\ and the features is the highest, and the \texttt{galaxy} objects have the lowest values. This is consistent with the fact that \texttt{ss} sources—mostly bright, well-measured point sources—dominate the \R{} class (\autoref{fig:posterior_byset}), whereas galaxies are more extended and noisier, making their catalog features less informative for distinguishing real transients from artifacts.

The feature categories that drive MI also vary by data type. On average, for \texttt{gaia} and \texttt{ss} objects, MI is higher for the photometric features. Since the majority of \R{} objects are \texttt{ss} objects, and the same is true for \B{} and \texttt{gaia} objects, this behavior follows the same trend seen in \autoref{fig:corr_by_label_pred_features}, where for both \R{} and \B{}, the highest MI is for photometric features. For \texttt{galaxy} objects, MI is higher for the error features, suggesting that error measurement is important to classify extended sources. For \texttt{tns} objects, MI is higher for the astrometric features. For \texttt{reliability\_cuts} objects, the MI for photometric and error features could not be completely calculated due to missing flux values. 
Since all MI values are moderate to low, the \rel\ is not particularly biased against any of the mentioned features that describe the source. As visual inspections (\autoref{sec:interpretability-umap}) and the MI values presented here have shown, the flux intensity of the objects presents the strongest level of dependence on the \rel .

\subsubsection{MI in the latent space}

We can use MI to gain a high-level understanding of how the information learned by the model relates to physical, interpretable variables. For this purpose, we use the mean MI across the 32 neurons from the first linear layer of the CNN model with \rel{} and the mean MI across the 32 neurons with each \DiaSource{} feature. 

\begin{figure}
    \centering
    \includegraphics[width=1\linewidth]{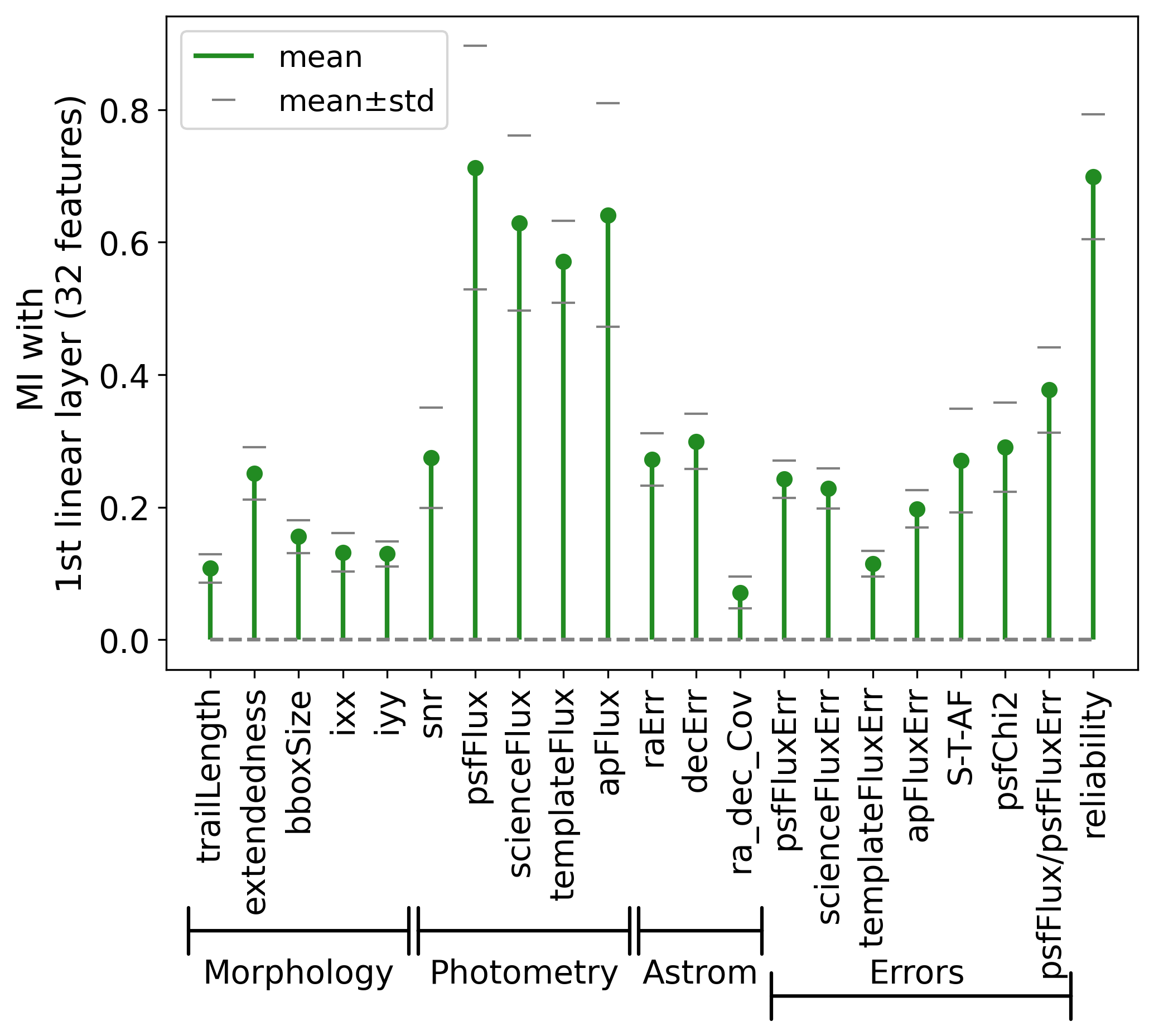}
    \caption{Average (and standard deviation) of the Mutual Information (MI) between the first linear layer (32 neurons) of the \V3 model and \DiaSource{} catalog features for the test data used to validate the \V3 model. The last column is the average MI between the neurons and \rel . As in \autoref{fig:corr_pred_features}-\autoref{fig:corr_by_set_zoo_pred_features}, the 20 \DiaSource{} features are divided into 5 groups: morphological, photometric, astrometric, and error features.}
    \label{fig:mi_ls32_features}
\end{figure}

In \autoref{fig:mi_ls32_features}, we show the mean  MI between the 32 neurons and each \DiaSource{} feature. While the rest of the discussion will be based on the average of the MIs between each of the 32 neurons and the target feature, we note that each neuron independently has a high-to-moderate dependence on the \rel. The neurons can moderately account for the uncertainty of $\sim 20\%$ of the features; as seen before, these are the photometric features.  Meanwhile, all neurons present a low dependence on the morphological features, and a medium-low dependence on the astrometric and error features. This hierarchy, photometry $>$ astrometry/errors $>$ morphology, mirrors the pattern seen throughout the MI \rel{} analysis  (\autoref{sec:interpretability-umap} and  \autoref{fig:corr_pred_features}-\autoref{fig:corr_by_set_zoo_pred_features}), suggesting that the 32-neuron layer preserves the same feature prioritization as the earlier 256-neuron layer.

\begin{figure}
    \centering
    \includegraphics[width=1\linewidth]{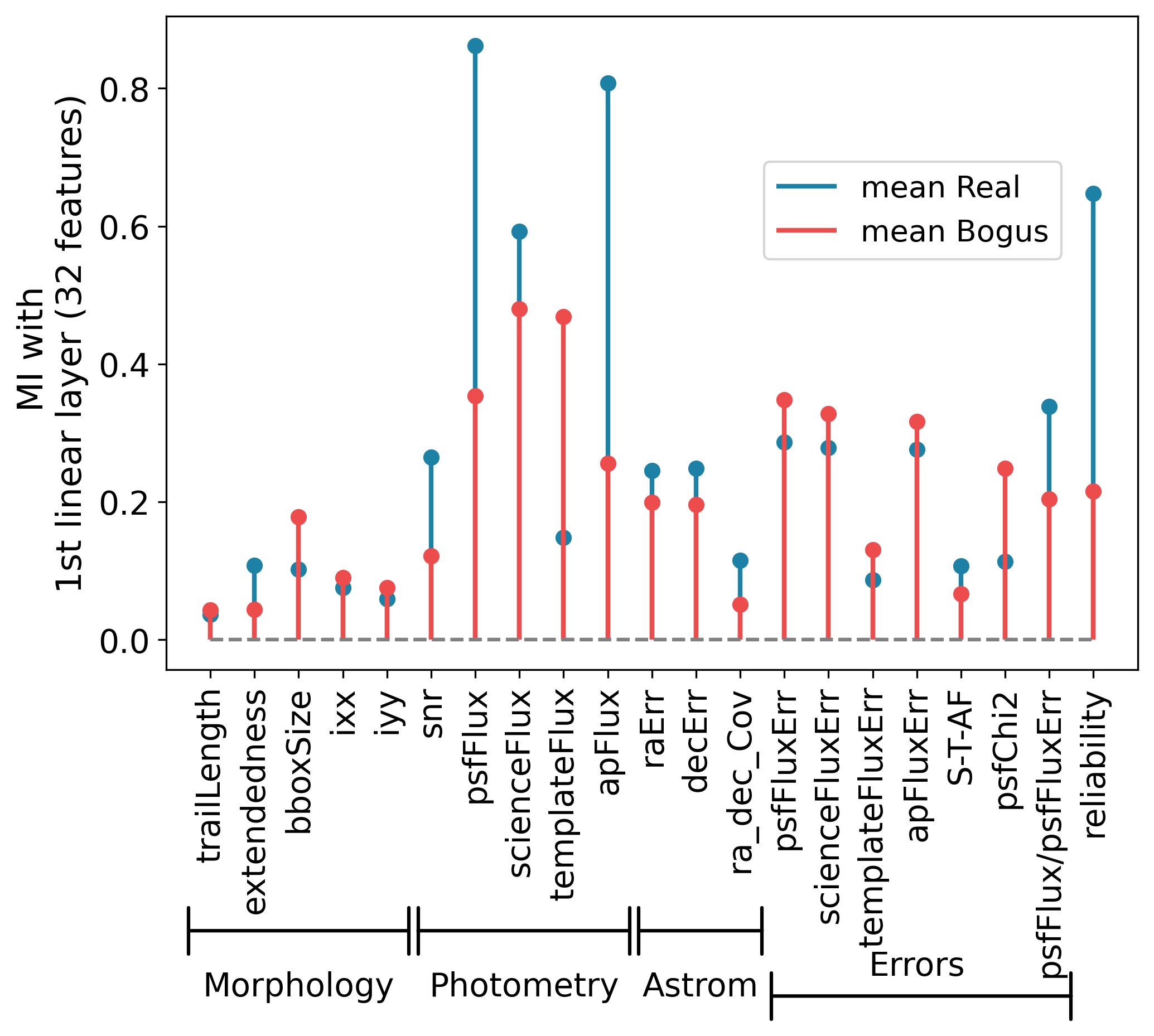}
    \caption{As in \autoref{fig:mi_ls32_features} but for MI is calculated independently for objects whose ground truth is \R{} (blue) and \B{} (red).}
    \label{fig:mi_by_label_ls32_features}
\end{figure}

In \autoref{fig:mi_by_label_ls32_features}, we show the mean of the MI between the 32-CNN neurons and the respective \DiaSource{} features, but the MI is calculated independently for ground-truth \R{} (blue) and \B{} (red). As in the previous case, the MI is higher for \R{} sources, reaching values $>0.7$ for \texttt{psfFlux} and \texttt{apFlux}. For both groups, MI values are higher for photometric features and lowest for morphological features. Across both classes, photometric features dominate, and morphological features contribute least, reinforcing that \V3's internal representations are primarily flux-driven. The stronger MI between the 32 neurons and \rel{} for the \R{} class reflects a propensity of the model to commit type I errors (False positives), and reflects and reinforces the impression gathered from visual inspection in \autoref{sec:interpretability-umap}: the diversity of \B{} presentations, and their evolution as the LSST pipeline and system mature, makes the robust identification of \B{} a hard task.

\section{Conclusions}
We described the LSST Machine Learning (ML)-reliability model, a core element of the LSST Data Processing pipeline that measures the likelihood of sources detected in the Different Image Analysis (DIA) of being astrophysical in nature, encoding it in a single 0-1 numerical value referred to as \rel. The ML-reliability model is, currently, the only neural-network element of the LSST processing pipeline. 

The \rel{} is distributed to users of the LSST data for all DIA detections shared with the Alert Brokers as an element of the Alert Packets \citep{10.71929/rubin/3020139}. Internally, \rel{} is used to select sources detected in the DIA process for further analysis \citep{RTN-095, RTN-111}. In the pre-LSST data releases (DP1, \citealt{10.71929/rubin/2570308} and DP2, \citealt{RTN-111}), given the high volume of \DiaSource{}s produced by the AP pipeline in the early stages of the project and while the system and pipelines are rapidly evolving, conservative cuts on \rel{} have been an effective tool to mitigate the impact of large numbers of detections on the APDB (\autoref{sec:thresholds}).

Since it is an element of the LSST pipeline, the ML-reliability model is bound to both performance and computational requirements (described in \autoref{sec:req-ML-reliability model}). The stringent deployment time requirements in particular motivated the design of a lightweight convolutional neural network (\autoref{sec:cnn}), while the impact of architectural choices on performance is assessed by comparing the results of the model with more sophisticated architectures that, however, would not meet the computational requirements \citep{inada2026transformer}. We found that, at this stage, the CNN performs near-optimally based on the availability of data and labels for training (see \autoref{sec:v23}), and focused the improvements on producing increasingly better training datasets, as described in \autoref{sec:data}.

The LSST ML-reliability model is constantly updated. Every new round of fine-tuning incorporates the most recent Rubin data to match the model weights with the most up-to-date processed data. Since the model follows a traditional supervised ML training framework, where time and resources are necessary to collect data, labels, and to train and validate every model version, the \rel\ is, and will be, a step behind the newest data. This will be true until the LSST reaches stability (\ie{} full template generation, pipeline stability, instrument calibration). This also motivates the need to release new versions of the model as system commissioning and data processing pipeline changes modify the characteristics of the underlying images. At the time of writing, three versions of the ML-reliability model have been released and implemented in data release products, and each of these versions was described here (\autoref{sec:ML-reliability model} and \autoref{sec:performance}).

Across the three released versions, training has been based on synthetic injections (\V1, pre-LSST, implemented on Data Preview 1, LSSTComCam data), on real data labeled by both experts and by citizen scientists (\V2, implemented on Data Preview 2, LSSTCam data) or on a combination of both (\V3, implemented on the Alert Production pipeline). We found that a combination of detections and injections improves the predictions (\autoref{sec:comparison}) and, accordingly, new versions of the model will also incorporate LSSTCam injections following more recent versions of the LSST pipeline.

To secure low-noise labels, we conducted a public-facing citizen science project within the Zooniverse platform \citep{simpson2014zooniverse}, the `Rubin Difference Detectives' (\autoref{sec:zooniverse}). This project was launched on November 25, 2025, and ran for roughly seven months. 
2,650 volunteers provided 1,755,643 classifications, leading to 282,196 classified DIA detections. A Bayesian analysis followed to refine the Zooniverse classifications, which led to a subset of 16,506 high-confidence labels evenly split between \R{} and \B.

Comparing the performance of \V2, trained entirely on the Zooniverse high-confidence labels, and \V3, trained on Zooniverse data and injections, we have shown that, at this stage, the ML-reliability model training requires the presence of fakes to meet performance requirements. The real data available to train the model does not have enough instances to use as the unique training dataset, and since removing low-confidence labels biases the data to high SNR sources (see \autoref{eq:bayes2} and \autoref{sec:comparison}).

The generation of the data for the Zooniverse project was accomplished by cross-matching LSST DIA detections with a number of catalogs, including TNS, Gaia, and the LSST internal Galaxy and SS catalogs (\autoref{sec:zooniverse} and \autoref{tab:total_data_zoo_analysis}). This provenance is then leveraged to analyze the response of ML-reliability to the characteristics and nature of the DIA detections.
We conducted a qualitative and quantitative, information-theory-based analysis of the response of the model to different properties of the \DiaSource{}s: measured properties of the \DiaSource{} catalog and derived quantities, as well as the catalog identification of the sources from cross-matching. We find that the model heavily leverages photometric properties, while relying less on astrometric and morphological characteristics. Isolated, high SNR sources are classified with more confidence and more accuracy, as expected, and those typically correspond to Solar System objects in the training data. Conversely, variable stars (many of which are cross-matches with Gaia sources) constitute one of the most problematic classes due to the complexity of DIA subtraction in the presence of a PSF source in both \tmpl{} and \sci{} images. As the LSST templates and the DIA and AP pipelines are refined, we expect the task of classifying these sources to become easier, while the model itself will continue to be trained and improved. This analysis demonstrates that the diversity of presentation of \B{} DIA detections is difficult to convey and quantify with a single number. The patterns that determine the veracity of a \R{} source are encoded more clearly in the NN latent space, while the \B{} sources, presenting in a variety of different ways, are distributed throughout the majority of the latent space.

The \rel\ provides a single numerical metric for all the diversity of known real and artifact objects. This alone is an already difficult task. Furthermore, the CNN used here, subject to computational requirements that limit the architectural complexity, has fewer than 100K trainable parameters and meets the system's performance requirements and computing time.
Our exhaustive analysis of its performance provides clear pathways to improvement and refinement. This document also provides visibility into the complexities of the tasks and nuances in the \rel{} as returned by the LSST AP pipeline, which will be important for the LSST users to leverage the \rel{} effectively for their downstream tasks.


%

\begin{acknowledgments}
\section*{Acknowledgments}
We thank the Rubin Education and Public Outreach (EPO) team and the Zooniverse team for their assistance with the preparation and launch of Rubin Difference Detectives on the Zooniverse Platform.
We are grateful to all the volunteers who contribute to the Rubin Difference Detectives project. 
We thank J G Weston, S J Smartt, H F Stevance, F Stoppa, K W Smith, D  Magill, L Eastman, X Sheng, and M Nicholl for their contributions to the Rubin Difference Detectives project as experts.
This publication uses data generated via the Zooniverse.org platform, development of which is funded by generous support, including from the National Science Foundation, NASA, the Institute of Museum and Library Services, UKRI, a Global Impact Award from Google, and the Alfred P. Sloan Foundation.
This material is based upon work supported by the University of Delaware Graduate
College through the Unidel Distinguished Graduate Scholar Award. Any opinions,
findings, and conclusions or recommendations expressed in this material are those of the author(s).
Tatiana Acero-Cuellar thanks the LSST-DA Data Science Fellowship Program, which is funded by LSST-DA, the Brinson Foundation, the WoodNext Foundation, and the Research Corporation for Science Advancement Foundation; her participation in the program has benefited this work.
This work used the resources of the Rubin US Data Facility hosted by the SLAC Shared Science Data Facility (S3DF) at SLAC National Accelerator Laboratory, funded by Department of Energy under Contract No. DE-AC02-76SF00515.
This material is based upon work supported in part by the National Science Foundation through Cooperative Agreements AST-1258333 and AST-2241526 and Cooperative Support Agreements AST-1202910 and 2211468 managed by the Association of Universities for Research in Astronomy (AURA), and the Department of Energy under Contract No. DE-AC02-76SF00515 with the SLAC National Accelerator Laboratory managed by Stanford University. Additional Rubin Observatory funding comes from private donations, grants to universities, and in-kind support from LSST-DA Institutional Members.
\end{acknowledgments}

\facilities{Rubin:Simonyi (LSSTComCam, LSSTCam), USDAC, USDF}


\software{\texttt{Pytorch} \citep{paszke2019pytorch},
\texttt{ScikitLearn} \citep{pedregosa2011scikit},
\texttt{NumPy} \citep{harris2020array},
\texttt{Pandas}\citep{mckinney2010data},
\texttt{Matplotlib} \citep{4160265},
\texttt{SciPy} \citep{virtanen2020scipy},
\texttt{Astropy} \citep{robitaille2013astropy},
\texttt{Keras} \citep{chollet2015keras},
\texttt{tqdm} \citep{da2019tqdm},
\texttt{seaborn} \citep{Waskom2021},
\texttt{LSST Science Pipeline} \citep{10.71929/rubin/2570545}.
}


\appendix
\section{On the dependency of \rel{} predictions on \DiaSource{} characteristics} \label{app:UMAP}

The 256-neuron latent layer of the ML-reliability model is shown in a 2D UMAP projection as in \autoref{sec:interpretability-umap}, color-coded by each of the \DiaSource{} features in a bivariate color map that separates the \R{} and \B{} ground truth labels for the \V3 test data and for the real-post-release dataset (see \autoref{sec:data-additional} and \autoref{sec:interpretability-umap}). 
\begin{figure}
    \centering
    \includegraphics[width=1\linewidth]{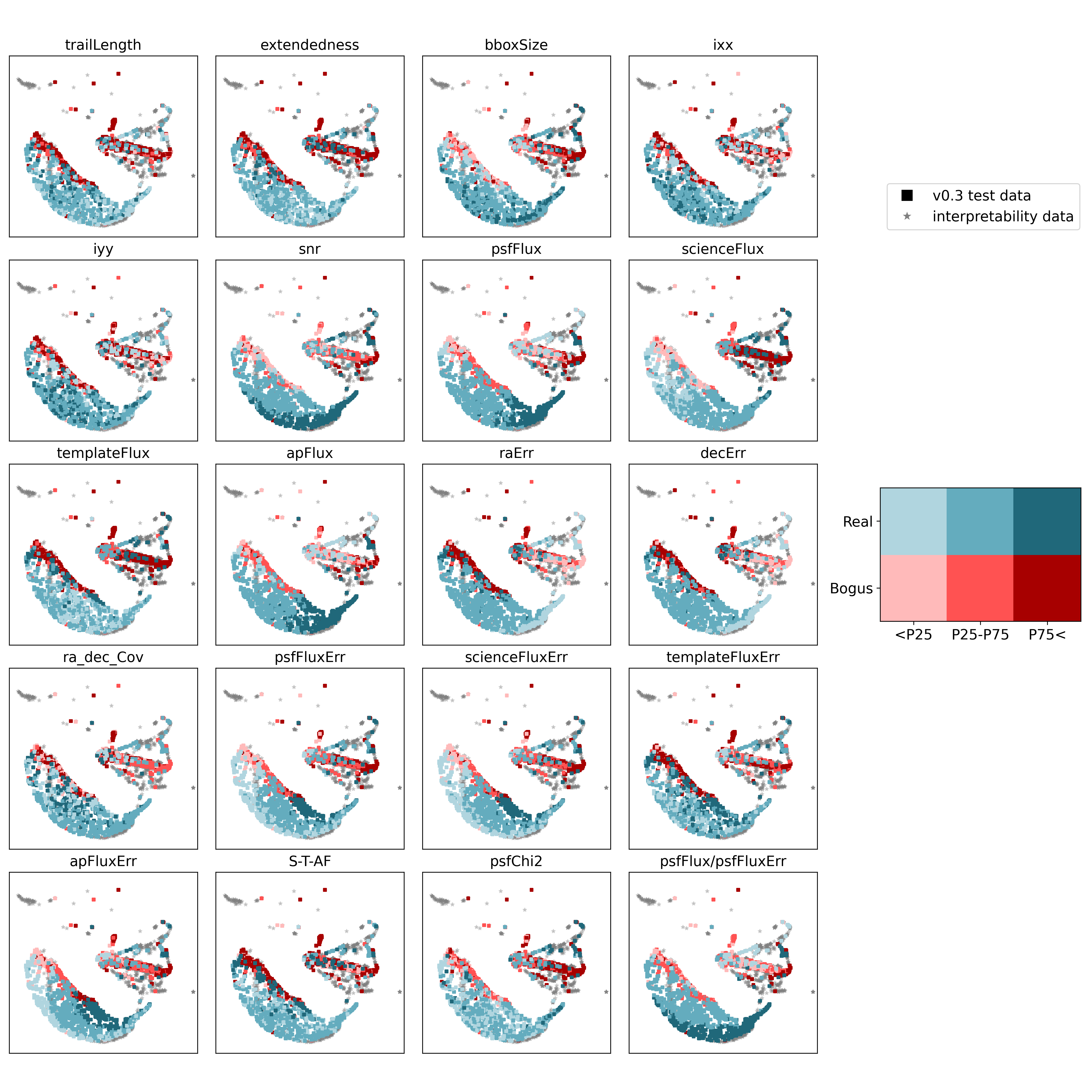}
    \caption{As in \autoref{fig:umap} but for all \DiaSource{} features, UMAP 2D projection of the 256-neurons layer of the ML-reliability model (last convolutional layer, flattened) color-coded following a bivariate color scheme splitting data by \R{} and \B{} ground truth label. The color square markers show the test data used to validate the \V3 model, and the gray star markers indicate new data that was collected after the \V3 model was released (new-post-release data). Blue and red shades indicate ground truth \R{}s and \B{}, respectively. The different saturation levels indicate whether the respective feature value falls within one of the three different thresholds: low: $<$25th, mid: 25th–75th, high: $>$75th. See \autoref{sec:interpretability-umap} for a discussion of this figure.}
    \label{fig:umap_bi_indata}
\end{figure}

\begin{figure}
    \centering
    \includegraphics[width=1\linewidth]{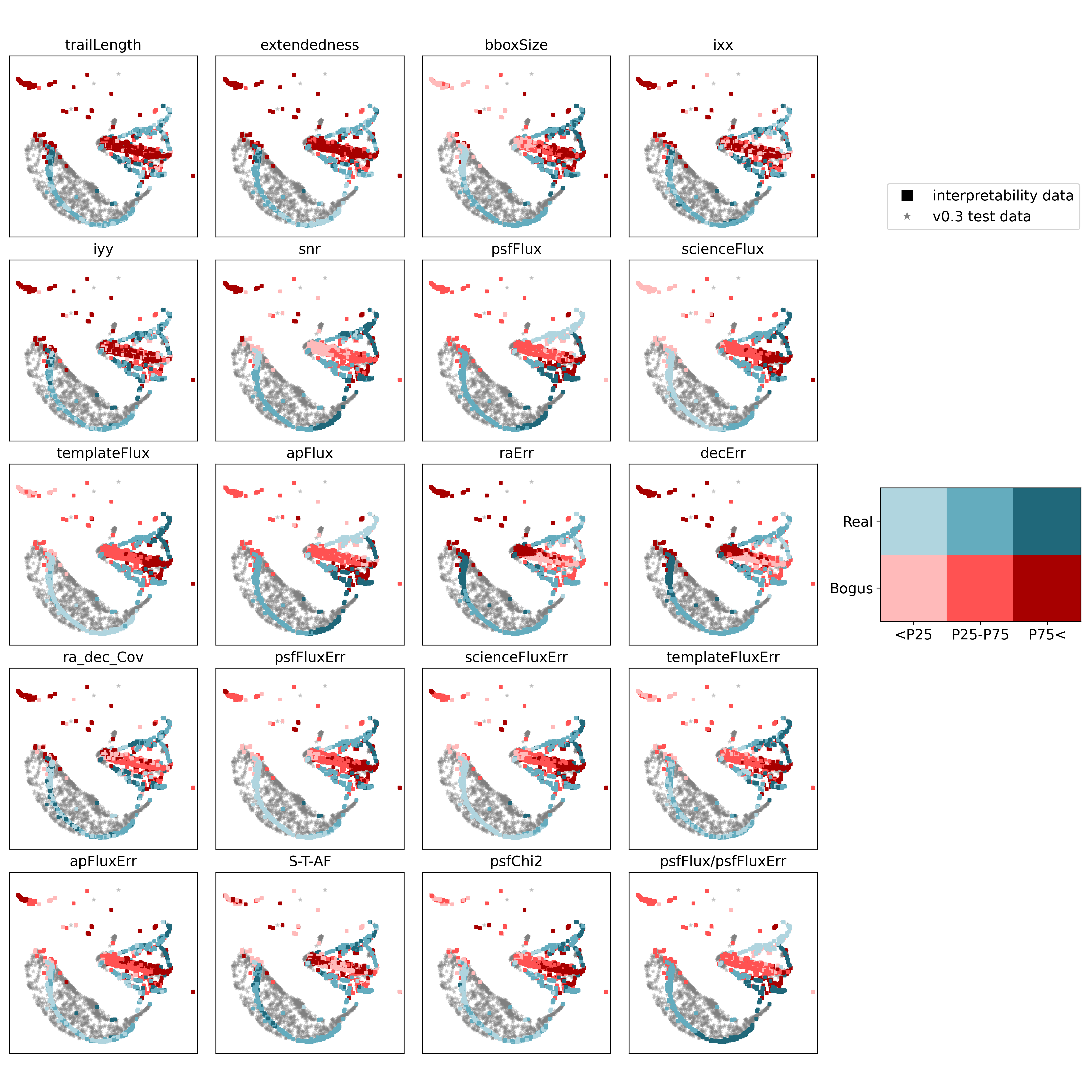}
    \caption{Same as \autoref{fig:umap_bi_indata}, but emphasising the new data collected after the release of \V3 model. See \autoref{sec:interpretability-umap} for a discussion of this figure. }
    \label{fig:umap_bi_new}
\end{figure}


\clearpage
\bibliography{main, lsst}{}
\bibliographystyle{aasjournal}


\end{document}